\documentclass[11pt,letterpaper]{article}
\usepackage[margin=1in]{geometry}
\usepackage{newtxtext}
\usepackage[T1]{fontenc}
\usepackage{amsmath,amssymb}
\usepackage[scale=0.9]{plex-sans}   %
\usepackage[scale=0.86]{plex-mono}
\usepackage{microtype}
\usepackage{booktabs,tabularx,array}
\usepackage{xcolor}
\usepackage{graphicx}
\usepackage{adjustbox}
\usepackage{tikz}
\usetikzlibrary{arrows.meta,positioning,fit,calc,decorations.pathreplacing,backgrounds}
\usepackage{pgfplots}
\usepackage{pgfplotstable}
\pgfplotsset{compat=1.18}
\usepgfplotslibrary{fillbetween}

\newcommand{\defnum}[2]{\expandafter\def\csname s1n@#1\endcsname{#2}}
\newcommand{\nm}[1]{\ifcsname s1n@#1\endcsname\csname s1n@#1\endcsname\else\textcolor{red!75!black}{\text{\sffamily\footnotesize[??\detokenize{#1}]}}\fi}

\defnum{acc-h5ad_gzip-kib}{2{,}533}
\defnum{acc-h5ad_gzip-overread}{1.4}
\defnum{acc-h5ad_gzip-req}{22}
\defnum{acc-h5ad_lzf-kib}{5{,}239}
\defnum{acc-h5ad_lzf-overread}{1.4}
\defnum{acc-h5ad_lzf-req}{22}
\defnum{acc-h5ad_none-kib}{8{,}813}
\defnum{acc-h5ad_none-overread}{1.4}
\defnum{acc-h5ad_none-req}{22}
\defnum{acc-s1-kib}{761}
\defnum{acc-s1-overread}{1.4}
\defnum{acc-s1-req}{8}
\defnum{acc-tenx_h5-kib}{1{,}487}
\defnum{acc-tenx_h5-overread}{1.3}
\defnum{acc-tenx_h5-req}{23}
\defnum{acc-zarr-kib}{8{,}164}
\defnum{acc-zarr-overread}{7.9}
\defnum{acc-zarr-req}{22}
\defnum{accN}{29}
\defnum{bestModelCount-cluster}{21}
\defnum{bestModelCount-gene_depth}{0}
\defnum{bestModelCount-nb}{8}
\defnum{bestModelCount-poisson}{0}
\defnum{bestOtherFormat}{rds (xz)}
\defnum{bestOtherFormatCount}{27}
\defnum{bn-gz-bpc}{4{,}291}
\defnum{bn-gz-egress}{360}
\defnum{bn-gz-store}{1{,}103}
\defnum{bn-gz-tb}{4.3}
\defnum{bn-ratio}{3.8}
\defnum{bn-s1-bpc}{1{,}126}
\defnum{bn-s1-egress}{94}
\defnum{bn-s1-store}{289}
\defnum{bn-s1-tb}{1.1}
\defnum{cappedTiers}{10 Gbit/s}
\defnum{chunk-hlca_core-393216-overread}{2.0}
\defnum{chunk-hlca_core-393216-size}{-0.5}
\defnum{chunk-hlca_core-4096-overread}{1.0}
\defnum{chunk-hlca_core-4096-size}{+8.0}
\defnum{chunk-hlca_core-49152-overread}{1.4}
\defnum{chunk-hlca_core-49152-size}{+0.0}
\defnum{chunk-pbmc10k_v3-393216-overread}{2.0}
\defnum{chunk-pbmc10k_v3-393216-size}{-0.5}
\defnum{chunk-pbmc10k_v3-4096-overread}{1.0}
\defnum{chunk-pbmc10k_v3-4096-size}{+9.6}
\defnum{chunk-pbmc10k_v3-49152-overread}{1.3}
\defnum{chunk-pbmc10k_v3-49152-size}{+0.0}
\defnum{chunk-tabula_muris_facs-393216-overread}{2.8}
\defnum{chunk-tabula_muris_facs-393216-size}{-0.2}
\defnum{chunk-tabula_muris_facs-4096-overread}{1.0}
\defnum{chunk-tabula_muris_facs-4096-size}{+3.5}
\defnum{chunk-tabula_muris_facs-49152-overread}{1.3}
\defnum{chunk-tabula_muris_facs-49152-size}{+0.0}
\defnum{codec-canonical-avx2-t1}{57}
\defnum{codec-canonical-avx2-t1-hi}{64}
\defnum{codec-canonical-avx2-t1-lo}{42}
\defnum{codec-canonical-avx2-t4}{191}
\defnum{codec-canonical-avx2-t4-hi}{226}
\defnum{codec-canonical-avx2-t4-lo}{93}
\defnum{codec-canonical-scalar-t1}{23}
\defnum{codec-canonical-scalar-t1-hi}{25}
\defnum{codec-canonical-scalar-t1-lo}{20}
\defnum{codec-canonical-scalar-t4}{86}
\defnum{codec-canonical-scalar-t4-hi}{98}
\defnum{codec-canonical-scalar-t4-lo}{54}
\defnum{codec-native-avx2-t1}{90}
\defnum{codec-native-avx2-t1-hi}{95}
\defnum{codec-native-avx2-t1-lo}{60}
\defnum{codec-native-avx2-t4}{271}
\defnum{codec-native-avx2-t4-hi}{318}
\defnum{codec-native-avx2-t4-lo}{112}
\defnum{codec-native-scalar-t1}{27}
\defnum{codec-native-scalar-t1-hi}{32}
\defnum{codec-native-scalar-t1-lo}{23}
\defnum{codec-native-scalar-t4}{95}
\defnum{codec-native-scalar-t4-hi}{119}
\defnum{codec-native-scalar-t4-lo}{68}
\defnum{codec_cpp-canonical-avx2-t1}{58}
\defnum{codec_cpp-canonical-avx2-t1-hi}{66}
\defnum{codec_cpp-canonical-avx2-t1-lo}{47}
\defnum{codec_cpp-canonical-avx2-t4}{221}
\defnum{codec_cpp-canonical-avx2-t4-hi}{257}
\defnum{codec_cpp-canonical-avx2-t4-lo}{167}
\defnum{codec_cpp-canonical-scalar-t1}{23}
\defnum{codec_cpp-canonical-scalar-t1-hi}{26}
\defnum{codec_cpp-canonical-scalar-t1-lo}{19}
\defnum{codec_cpp-canonical-scalar-t4}{86}
\defnum{codec_cpp-canonical-scalar-t4-hi}{105}
\defnum{codec_cpp-canonical-scalar-t4-lo}{68}
\defnum{codec_cpp-native-avx2-t1}{93}
\defnum{codec_cpp-native-avx2-t1-hi}{104}
\defnum{codec_cpp-native-avx2-t1-lo}{74}
\defnum{codec_cpp-native-avx2-t4}{330}
\defnum{codec_cpp-native-avx2-t4-hi}{389}
\defnum{codec_cpp-native-avx2-t4-lo}{234}
\defnum{codec_cpp-native-scalar-t1}{26}
\defnum{codec_cpp-native-scalar-t1-hi}{31}
\defnum{codec_cpp-native-scalar-t1-lo}{22}
\defnum{codec_cpp-native-scalar-t4}{106}
\defnum{codec_cpp-native-scalar-t4-hi}{124}
\defnum{codec_cpp-native-scalar-t4-lo}{85}
\defnum{comp-ae-cores}{31}
\defnum{comp-ae-cps}{1{,}588{,}745}
\defnum{comp-ae-gbit-gz}{55}
\defnum{comp-ae-gbit-s1}{14}
\defnum{comp-ae-gflop}{0.249}
\defnum{comp-ae-gpus-gz}{0.02}
\defnum{comp-ae-gpus-s1}{0.07}
\defnum{comp-ae-kcps}{1{,}589}
\defnum{comp-ae-mcps}{1.6}
\defnum{comp-cells-core}{52}
\defnum{comp-geneformer-cores}{0.1}
\defnum{comp-geneformer-cps}{3{,}413}
\defnum{comp-geneformer-gbit-gz}{0.12}
\defnum{comp-geneformer-gbit-s1}{0.031}
\defnum{comp-geneformer-gflop}{116}
\defnum{comp-geneformer-gpus-gz}{9}
\defnum{comp-geneformer-gpus-s1}{33}
\defnum{comp-geneformer-kcps}{3}
\defnum{comp-geneformer-mcps}{0.0}
\defnum{comp-nnz-cell}{1{,}799}
\defnum{comp-scgpt-cores}{0.0}
\defnum{comp-scgpt-cps}{1{,}635}
\defnum{comp-scgpt-gbit-gz}{0.056}
\defnum{comp-scgpt-gbit-s1}{0.015}
\defnum{comp-scgpt-gflop}{242}
\defnum{comp-scgpt-gpus-gz}{18}
\defnum{comp-scgpt-gpus-s1}{68}
\defnum{comp-scgpt-kcps}{2}
\defnum{comp-scgpt-mcps}{0.0}
\defnum{comp-scvi-cores}{11}
\defnum{comp-scvi-cps}{580{,}439}
\defnum{comp-scvi-gbit-gz}{20}
\defnum{comp-scvi-gbit-s1}{5.2}
\defnum{comp-scvi-gflop}{0.0461}
\defnum{comp-scvi-gpus-gz}{0.05}
\defnum{comp-scvi-gpus-s1}{0.19}
\defnum{comp-scvi-kcps}{580}
\defnum{comp-scvi-mcps}{0.6}
\defnum{comp-scvihvg-cores}{111}
\defnum{comp-scvihvg-cps}{5{,}778{,}400}
\defnum{comp-scvihvg-gbit-gz}{2e+02}
\defnum{comp-scvihvg-gbit-s1}{52}
\defnum{comp-scvihvg-gflop}{0.00463}
\defnum{comp-scvihvg-gpus-gz}{0.01}
\defnum{comp-scvihvg-gpus-s1}{0.02}
\defnum{comp-scvihvg-kcps}{5{,}778}
\defnum{comp-scvihvg-mcps}{5.8}
\defnum{comp-util}{40}
\defnum{concurrency-gain-first}{2.5}
\defnum{concurrency-gain-sustained}{7.9}
\defnum{concurrency-gain-sustained-n}{2}
\defnum{core-1-gbit}{0.4}
\defnum{core-1-mnnzs}{79}
\defnum{core-16-gbit}{2.4}
\defnum{core-16-mnnzs}{437}
\defnum{core-2-gbit}{0.7}
\defnum{core-2-mnnzs}{129}
\defnum{core-32-gbit}{2.9}
\defnum{core-32-mnnzs}{542}
\defnum{core-4-gbit}{1.1}
\defnum{core-4-mnnzs}{205}
\defnum{core-44-gbit}{3.0}
\defnum{core-44-mnnzs}{552}
\defnum{core-8-gbit}{1.7}
\defnum{core-8-mnnzs}{314}
\defnum{core-max}{44}
\defnum{core-n}{22}
\defnum{cores}{48}
\defnum{cpu}{Intel Xeon Gold 6226}
\defnum{cr-bpcells}{4.0}
\defnum{cr-csc_i32}{1.0}
\defnum{cr-csc_zstd19}{6.7}
\defnum{cr-h5ad_gzip}{3.4}
\defnum{cr-h5ad_lzf}{1.6}
\defnum{cr-h5ad_none}{1.0}
\defnum{cr-loom}{2.9}
\defnum{cr-mtx_gz}{2.6}
\defnum{cr-parquet_coo}{3.6}
\defnum{cr-rds_gz}{3.5}
\defnum{cr-rds_xz}{7.3}
\defnum{cr-s1}{12.2}
\defnum{cr-s1-hi}{16.3}
\defnum{cr-s1-lo}{5.8}
\defnum{cr-soma}{4.3}
\defnum{cr-tenx_h5}{5.5}
\defnum{cr-zarr}{4.3}
\defnum{cr-zarr3}{5.4}
\defnum{dec-best-other-name}{AnnData Zarr}
\defnum{dec-bpcells-cold-t4}{8}
\defnum{dec-csc_i32-cold-t4}{99}
\defnum{dec-csc_zstd19-cold-t4}{73}
\defnum{dec-h5ad_gzip-cold-t4}{29}
\defnum{dec-h5ad_lzf-cold-t4}{50}
\defnum{dec-h5ad_none-cold-t4}{73}
\defnum{dec-lead}{1.65}
\defnum{dec-lead-hi}{1.70}
\defnum{dec-lead-lo}{1.49}
\defnum{dec-lead-src}{1.22}
\defnum{dec-lead-src-hi}{1.36}
\defnum{dec-lead-src-lo}{1.11}
\defnum{dec-loom-cold-t4}{3}
\defnum{dec-mtx_gz-cold-t4}{12}
\defnum{dec-paired-n}{29}
\defnum{dec-paired1-n}{22}
\defnum{dec-parquet_coo-cold-t4}{36}
\defnum{dec-rds_gz-cold-t4}{19}
\defnum{dec-rds_xz-cold-t4}{14}
\defnum{dec-s1-close-wins}{0}
\defnum{dec-s1-cold-t4}{192}
\defnum{dec-s1-fastest-count}{27}
\defnum{dec-s1-fastest1-count}{0}
\defnum{dec-s1-slower-max-mnnz}{11}
\defnum{dec-s1-t1}{81}
\defnum{dec-s1-warm}{215}
\defnum{dec-s1-warm-fastest}{5}
\defnum{dec-s1canonical-cold-t4}{147}
\defnum{dec-s1src-fastest}{22}
\defnum{dec-s1src-t4}{147}
\defnum{dec-soma-cold-t4}{33}
\defnum{dec-speedup-best-other}{1.9}
\defnum{dec-speedup-best-other-hi}{2.8}
\defnum{dec-speedup-best-other-lo}{1.0}
\defnum{dec-speedup-each}{1.65}
\defnum{dec-speedup-each-hi}{2.81}
\defnum{dec-speedup-each-lo}{0.90}
\defnum{dec-tenx_h5-cold-t4}{24}
\defnum{dec-warm-leader}{CSC, int32}
\defnum{dec-warm-leader-rate}{286}
\defnum{dec-warm-leader-wins}{21}
\defnum{dec-warm-n}{29}
\defnum{dec-zarr-cold-t4}{105}
\defnum{dec-zarr3-cold-t4}{62}
\defnum{delivered-s3_0.1g}{0.10}
\defnum{delivered-s3_10g}{9.13}
\defnum{delivered-s3_1g}{1.00}
\defnum{delivered-s3_1g_wan}{1.00}
\defnum{eco-cpp-s1}{0.07}
\defnum{eco-py-read-10x}{1.26}
\defnum{eco-py-read-h5ad}{0.88}
\defnum{eco-py-singlet}{0.71}
\defnum{eco-r-read10x}{3.78}
\defnum{eco-r-read10x-seurat}{5.04}
\defnum{eco-r-readh5ad}{1.88}
\defnum{eco-r-singlet-sce}{0.76}
\defnum{eco-r-singlet-seurat}{1.86}
\defnum{ent-bitpack256_gaps-h1}{5.54}
\defnum{ent-bitpack256_gaps-left}{31}
\defnum{ent-fixed_bytes-h1}{3.70}
\defnum{ent-fixed_bytes-left}{54}
\defnum{ent-h0-pair}{7.4}
\defnum{ent-h0-streams}{7.4}
\defnum{ent-h0-vs-floor}{1.4}
\defnum{ent-leb128_gaps-h1}{3.86}
\defnum{ent-leb128_gaps-left}{52}
\defnum{ent-n}{22}
\defnum{ent-pz2_avx2-h1}{7.99}
\defnum{ent-pz2_avx2-left}{0}
\defnum{ent-rans0_gaps-h1}{7.99}
\defnum{ent-rans0_gaps-left}{0}
\defnum{ent-raw_u32-h1}{2.83}
\defnum{ent-raw_u32-left}{65}
\defnum{ent-s1-h0}{7.999}
\defnum{ent-s1-h1}{7.995}
\defnum{ent-s1-h1-lo}{7.967}
\defnum{ent-s1-zstd-pct}{100.0}
\defnum{ent-streamvbyte_gaps-h1}{3.22}
\defnum{ent-streamvbyte_gaps-left}{60}
\defnum{ent-zstd19_leb_gaps-h1}{7.98}
\defnum{ent-zstd19_leb_gaps-left}{0}
\defnum{ent-zstd3_leb_gaps-h1}{7.99}
\defnum{ent-zstd3_leb_gaps-left}{0}
\defnum{ext-gtex_bulk-ratio-best}{1.3}
\defnum{ext-gtex_bulk-ratio-h5ad_gzip}{2.6}
\defnum{ext-gtex_bulk-s1}{10.19}
\defnum{ext-nytimes_bow-ratio-best}{1.2}
\defnum{ext-nytimes_bow-ratio-h5ad_gzip}{2.4}
\defnum{ext-nytimes_bow-s1}{8.04}
\defnum{fig1b-dataset}{HLCA core}
\defnum{fig1b-tier}{1 Gbit/s}
\defnum{figlim-write-cells-hi}{584{,}944}
\defnum{figlim-write-cells-lo}{11{,}769}
\defnum{figlim-write-gz-m}{2.5}
\defnum{figlim-write-gz-t}{22}
\defnum{figlim-write-n}{3}
\defnum{figlim-write-s1-m}{8}
\defnum{figlim-write-s1-m-hi}{11}
\defnum{figlim-write-s1-m-lo}{7}
\defnum{figlim-write-s1-rank}{8}
\defnum{figlim-write-s1-t}{14}
\defnum{figlim-write-s1-t-hi}{14}
\defnum{figlim-write-s1-t-lo}{11}
\defnum{frac-bestother-0.01}{68}
\defnum{frac-bestother-0.01-name}{zstd-19}
\defnum{frac-bestother-0.1}{65}
\defnum{frac-bestother-0.1-name}{zstd-19}
\defnum{frac-bestother-0.25}{60}
\defnum{frac-bestother-0.25-name}{zstd-19}
\defnum{frac-bestother-1}{48}
\defnum{frac-bestother-1-name}{zstd-19}
\defnum{frac-cross-gbit}{0.32}
\defnum{frac-cross-name}{zstd-19}
\defnum{frac-gain-0.01}{1}
\defnum{frac-gain-0.1}{13}
\defnum{frac-gain-0.25}{29}
\defnum{frac-gain-1}{71}
\defnum{frac-practical-0.01}{95}
\defnum{frac-practical-0.1}{89}
\defnum{frac-practical-0.25}{82}
\defnum{frac-practical-1}{61}
\defnum{frac-s1-0.01}{94}
\defnum{frac-s1-0.1}{79}
\defnum{frac-s1-0.25}{64}
\defnum{frac-s1-1}{35}
\defnum{frac-s1-32c}{90}
\defnum{frac-s1oftrend-0.01}{96}
\defnum{frac-s1oftrend-0.1}{97}
\defnum{frac-s1oftrend-0.25}{97}
\defnum{frac-s1oftrend-1}{76}
\defnum{frac-trend-0.01}{98}
\defnum{frac-trend-0.1}{82}
\defnum{frac-trend-0.25}{66}
\defnum{frac-trend-1}{47}
\defnum{fracOnesMaxPct}{89}
\defnum{fracOnesMedianPct}{62}
\defnum{fracOnesMinPct}{6}
\defnum{gain-cluster}{0.18}
\defnum{gain-cluster-hi}{1.08}
\defnum{gain-cluster-lo}{-1.91}
\defnum{gain-gene_depth}{0.11}
\defnum{gain-gene_depth-hi}{0.75}
\defnum{gain-gene_depth-lo}{-1.93}
\defnum{gain-nb}{0.08}
\defnum{gain-nb-hi}{0.52}
\defnum{gain-nb-lo}{-1.22}
\defnum{gain-poisson}{-0.41}
\defnum{gain-poisson-hi}{0.23}
\defnum{gain-poisson-lo}{-540.78}
\defnum{inf-100-best-cps}{40{,}617}
\defnum{inf-100-best-io}{64}
\defnum{inf-100-best-share}{48}
\defnum{inf-100-gain}{67}
\defnum{inf-100-share-8}{7}
\defnum{inf-30-best-cps}{59{,}038}
\defnum{inf-30-best-io}{64}
\defnum{inf-30-best-share}{70}
\defnum{inf-30-gain}{30}
\defnum{inf-30-share-8}{22}
\defnum{isaBest}{AVX2}
\defnum{kern-bitpack256_gaps-bits}{14.0}
\defnum{kern-bitpack256_gaps-gbit}{7.27}
\defnum{kern-bitpack256_gaps-mnnzs}{519}
\defnum{kern-entropy-fastest}{zstd-3}
\defnum{kern-entropy-fastest-x}{2.4}
\defnum{kern-fixed_bytes-bits}{32.0}
\defnum{kern-fixed_bytes-gbit}{29.05}
\defnum{kern-fixed_bytes-mnnzs}{908}
\defnum{kern-floor-bits}{5.05}
\defnum{kern-front-n}{6}
\defnum{kern-leb128_gaps-bits}{16.2}
\defnum{kern-leb128_gaps-gbit}{6.86}
\defnum{kern-leb128_gaps-mnnzs}{424}
\defnum{kern-n}{22}
\defnum{kern-pz2_avx2-bits}{5.3}
\defnum{kern-pz2_avx2-gbit}{0.44}
\defnum{kern-pz2_avx2-mnnzs}{83}
\defnum{kern-rans0_gaps-bits}{7.5}
\defnum{kern-rans0_gaps-gbit}{0.59}
\defnum{kern-rans0_gaps-mnnzs}{79}
\defnum{kern-raw_u32-bits}{64.0}
\defnum{kern-raw_u32-gbit}{40.22}
\defnum{kern-raw_u32-mnnzs}{628}
\defnum{kern-s1-above-floor-pct}{5}
\defnum{kern-s1-knee-gbit}{0.44}
\defnum{kern-s1-on-front}{yes}
\defnum{kern-store-mnnzs}{845}
\defnum{kern-store-x}{10}
\defnum{kern-streamvbyte_gaps-bits}{20.0}
\defnum{kern-streamvbyte_gaps-gbit}{11.04}
\defnum{kern-streamvbyte_gaps-mnnzs}{551}
\defnum{kern-zstd19_leb_gaps-bits}{7.5}
\defnum{kern-zstd19_leb_gaps-gbit}{1.41}
\defnum{kern-zstd19_leb_gaps-mnnzs}{187}
\defnum{kern-zstd3_leb_gaps-bits}{8.2}
\defnum{kern-zstd3_leb_gaps-gbit}{1.64}
\defnum{kern-zstd3_leb_gaps-mnnzs}{200}
\defnum{ladder-L0_csc_i32}{64.00}
\defnum{ladder-L1_leb128}{27.39}
\defnum{ladder-L2_gaps_leb_zstd3}{8.20}
\defnum{ladder-L3_gaps_leb_zstd19}{7.50}
\defnum{ladder-L4_s1_payload}{5.22}
\defnum{ladder-floor}{4.89}
\defnum{linkuse-s3_0.1g}{73}
\defnum{linkuse-s3_10g}{6}
\defnum{linkuse-s3_1g}{59}
\defnum{localDisk}{1.7T spinning disk (PERC H730P Adp)}
\defnum{mb3-anndata_zarr_lazy-batch}{300}
\defnum{mb3-anndata_zarr_lazy-first}{0.36}
\defnum{mb3-batches}{600}
\defnum{mb3-s1_stream-batch}{9}
\defnum{mb3-s1_stream-first}{0.06}
\defnum{mb3-soma_ml-batch}{958}
\defnum{mb3-soma_ml-first}{12.35}
\defnum{mb3-zarr3_shard-batch}{55}
\defnum{mb3-zarr3_shard-first}{0.27}
\defnum{memGB}{1506}
\defnum{nCellsTotal}{16{,}788{,}473}
\defnum{nDatasets}{27}
\defnum{nMatrices}{29}
\defnum{nProtocolClasses}{11}
\defnum{nbBinningErrPctMax}{0.07}
\defnum{net-csc-at-1g}{16}
\defnum{net-ds-bytes-per-cell}{1{,}264}
\defnum{net-ds-cells-at-1g}{98{,}898}
\defnum{net-ds-decoder-cells}{139{,}922}
\defnum{net-ds-local-cells}{22{,}852}
\defnum{net-knee-compact-best}{0.76}
\defnum{net-knee-compact-best-name}{CSC + zstd-19}
\defnum{net-knee-s1}{1.1}
\defnum{net-knee-s1-per-core}{0.49}
\defnum{net-rtts-anndata_zarr_lazy}{6}
\defnum{net-rtts-s1_stream}{4}
\defnum{net-rtts-s1_stream_seq}{11}
\defnum{net-s1-at-1g}{190}
\defnum{net-s1-bits}{5.27}
\defnum{net-s1-mnnzs}{215}
\defnum{nnzTotalBillions}{18.7}
\defnum{ns-anndata_zarr_lazy-cps-0}{1{,}767}
\defnum{ns-anndata_zarr_lazy-cps-10}{1{,}667}
\defnum{ns-anndata_zarr_lazy-cps-100}{1{,}063}
\defnum{ns-anndata_zarr_lazy-cps-200}{742}
\defnum{ns-anndata_zarr_lazy-cps-30}{1{,}428}
\defnum{ns-anndata_zarr_lazy-cps-5}{1{,}720}
\defnum{ns-anndata_zarr_lazy-first-0}{0.52}
\defnum{ns-anndata_zarr_lazy-first-10}{0.49}
\defnum{ns-anndata_zarr_lazy-first-100}{0.87}
\defnum{ns-anndata_zarr_lazy-first-200}{1.25}
\defnum{ns-anndata_zarr_lazy-first-30}{0.65}
\defnum{ns-anndata_zarr_lazy-first-5}{0.47}
\defnum{ns-anndata_zarr_lazy-kib}{17{,}910}
\defnum{ns-anndata_zarr_lazy-req}{18}
\defnum{ns-dataset}{HLCA core}
\defnum{ns-s1-version}{1.3.3}
\defnum{ns-s1_stream-cps-0}{49{,}514}
\defnum{ns-s1_stream-cps-10}{49{,}072}
\defnum{ns-s1_stream-cps-100}{20{,}687}
\defnum{ns-s1_stream-cps-200}{10{,}616}
\defnum{ns-s1_stream-cps-30}{47{,}771}
\defnum{ns-s1_stream-cps-5}{48{,}830}
\defnum{ns-s1_stream-first-0}{0.06}
\defnum{ns-s1_stream-first-10}{0.12}
\defnum{ns-s1_stream-first-100}{0.57}
\defnum{ns-s1_stream-first-200}{1.08}
\defnum{ns-s1_stream-first-30}{0.22}
\defnum{ns-s1_stream-first-5}{0.09}
\defnum{ns-s1_stream-kib}{796}
\defnum{ns-s1_stream-req}{7}
\defnum{ns-soma_ml-cps-0}{552}
\defnum{ns-soma_ml-cps-10}{532}
\defnum{ns-soma_ml-cps-100}{406}
\defnum{ns-soma_ml-cps-200}{298}
\defnum{ns-soma_ml-cps-30}{513}
\defnum{ns-soma_ml-cps-5}{544}
\defnum{ns-soma_ml-first-0}{12.55}
\defnum{ns-soma_ml-first-10}{12.63}
\defnum{ns-soma_ml-first-100}{18.93}
\defnum{ns-soma_ml-first-200}{25.34}
\defnum{ns-soma_ml-first-30}{14.38}
\defnum{ns-soma_ml-first-5}{12.46}
\defnum{ns-soma_ml-kib}{68{,}092}
\defnum{ns-soma_ml-req}{21}
\defnum{ns-zarr3_shard-cps-0}{8{,}983}
\defnum{ns-zarr3_shard-cps-10}{3{,}100}
\defnum{ns-zarr3_shard-cps-100}{485}
\defnum{ns-zarr3_shard-cps-200}{249}
\defnum{ns-zarr3_shard-cps-30}{1{,}380}
\defnum{ns-zarr3_shard-cps-5}{4{,}578}
\defnum{ns-zarr3_shard-first-0}{0.32}
\defnum{ns-zarr3_shard-first-10}{0.39}
\defnum{ns-zarr3_shard-first-100}{1.80}
\defnum{ns-zarr3_shard-first-200}{3.37}
\defnum{ns-zarr3_shard-first-30}{0.72}
\defnum{ns-zarr3_shard-first-5}{0.31}
\defnum{ns-zarr3_shard-kib}{2{,}067}
\defnum{ns-zarr3_shard-req}{73}
\defnum{par-formats-n}{5}
\defnum{par-formats-of}{16}
\defnum{prot-first-over-median}{1.00}
\defnum{prot-first-over-median-p90}{1.08}
\defnum{prot-n}{1{,}238}
\defnum{r2-epoch-cells}{584{,}944}
\defnum{r2-epoch-crossover}{2.8}
\defnum{r2-epoch-h5ad}{104}
\defnum{r2-epoch-s1}{39}
\defnum{r2-epoch-zarr}{1091}
\defnum{r2-hlca_core-anndata_inmem-cps}{216{,}119}
\defnum{r2-hlca_core-anndata_inmem-first}{101.11}
\defnum{r2-hlca_core-anndata_inmem-gb_epoch}{2.57}
\defnum{r2-hlca_core-anndata_inmem-req_epoch}{1}
\defnum{r2-hlca_core-anndata_inmem-usd_s3}{0.231}
\defnum{r2-hlca_core-anndata_zarr_lazy-cps}{537}
\defnum{r2-hlca_core-anndata_zarr_lazy-first}{1.50}
\defnum{r2-hlca_core-anndata_zarr_lazy-gb_epoch}{19.51}
\defnum{r2-hlca_core-anndata_zarr_lazy-req_epoch}{20{,}222}
\defnum{r2-hlca_core-anndata_zarr_lazy-usd_s3}{1.764}
\defnum{r2-hlca_core-edge}{15}
\defnum{r2-hlca_core-gbit1}{0.44}
\defnum{r2-hlca_core-gbit8}{2.39}
\defnum{r2-hlca_core-rtt}{70}
\defnum{r2-hlca_core-s1_stream-cps}{6{,}130}
\defnum{r2-hlca_core-s1_stream-first}{0.67}
\defnum{r2-hlca_core-s1_stream-gb_epoch}{0.92}
\defnum{r2-hlca_core-s1_stream-req_epoch}{8{,}835}
\defnum{r2-hlca_core-s1_stream-usd_s3}{0.086}
\defnum{r2-hlca_core-s1_stream@32x4-cps}{15{,}089}
\defnum{r2-hlca_core-s1_stream@32x4-first}{0.63}
\defnum{r2-hlca_core-s1_stream@32x4-gb_epoch}{0.92}
\defnum{r2-hlca_core-s1_stream@32x4-req_epoch}{8{,}835}
\defnum{r2-hlca_core-s1_stream@32x4-usd_s3}{0.086}
\defnum{r2-hlca_core-s1_stream@64x8-cps}{23{,}177}
\defnum{r2-hlca_core-s1_stream@64x8-first}{0.59}
\defnum{r2-hlca_core-s1_stream@64x8-gb_epoch}{0.92}
\defnum{r2-hlca_core-s1_stream@64x8-req_epoch}{8{,}835}
\defnum{r2-hlca_core-s1_stream@64x8-usd_s3}{0.086}
\defnum{r2-hlca_core-zarr3_shard-cps}{340}
\defnum{r2-hlca_core-zarr3_shard-first}{2.09}
\defnum{r2-hlca_core-zarr3_shard-gb_epoch}{2.25}
\defnum{r2-hlca_core-zarr3_shard-req_epoch}{83{,}476}
\defnum{r2-hlca_core-zarr3_shard-usd_s3}{0.236}
\defnum{r2-pbmc10k_v3-anndata_inmem-cps}{66{,}361}
\defnum{r2-pbmc10k_v3-anndata_inmem-first}{2.05}
\defnum{r2-pbmc10k_v3-anndata_inmem-gb_epoch}{0.06}
\defnum{r2-pbmc10k_v3-anndata_inmem-req_epoch}{1}
\defnum{r2-pbmc10k_v3-anndata_inmem-usd_s3}{0.005}
\defnum{r2-pbmc10k_v3-anndata_zarr_lazy-cps}{1{,}292}
\defnum{r2-pbmc10k_v3-anndata_zarr_lazy-first}{0.84}
\defnum{r2-pbmc10k_v3-anndata_zarr_lazy-gb_epoch}{0.10}
\defnum{r2-pbmc10k_v3-anndata_zarr_lazy-req_epoch}{604}
\defnum{r2-pbmc10k_v3-anndata_zarr_lazy-usd_s3}{0.010}
\defnum{r2-pbmc10k_v3-edge}{16}
\defnum{r2-pbmc10k_v3-gbit1}{0.34}
\defnum{r2-pbmc10k_v3-gbit8}{0.53}
\defnum{r2-pbmc10k_v3-rtt}{73}
\defnum{r2-pbmc10k_v3-s1_stream-cps}{7{,}142}
\defnum{r2-pbmc10k_v3-s1_stream-first}{0.33}
\defnum{r2-pbmc10k_v3-s1_stream-gb_epoch}{0.02}
\defnum{r2-pbmc10k_v3-s1_stream-req_epoch}{169}
\defnum{r2-pbmc10k_v3-s1_stream-usd_s3}{0.002}
\defnum{r2-pbmc10k_v3-s1_stream@32x4-cps}{12{,}299}
\defnum{r2-pbmc10k_v3-s1_stream@32x4-first}{0.34}
\defnum{r2-pbmc10k_v3-s1_stream@32x4-gb_epoch}{0.02}
\defnum{r2-pbmc10k_v3-s1_stream@32x4-req_epoch}{169}
\defnum{r2-pbmc10k_v3-s1_stream@32x4-usd_s3}{0.002}
\defnum{r2-pbmc10k_v3-s1_stream@64x8-cps}{22{,}283}
\defnum{r2-pbmc10k_v3-s1_stream@64x8-first}{0.35}
\defnum{r2-pbmc10k_v3-s1_stream@64x8-gb_epoch}{0.02}
\defnum{r2-pbmc10k_v3-s1_stream@64x8-req_epoch}{169}
\defnum{r2-pbmc10k_v3-s1_stream@64x8-usd_s3}{0.002}
\defnum{r2-pbmc10k_v3-zarr3_shard-cps}{534}
\defnum{r2-pbmc10k_v3-zarr3_shard-first}{1.62}
\defnum{r2-pbmc10k_v3-zarr3_shard-gb_epoch}{0.05}
\defnum{r2-pbmc10k_v3-zarr3_shard-req_epoch}{1{,}727}
\defnum{r2-pbmc10k_v3-zarr3_shard-usd_s3}{0.005}
\defnum{ratio-bpcells}{2.9}
\defnum{ratio-csc_i32}{12.2}
\defnum{ratio-csc_zstd19}{1.8}
\defnum{ratio-h5ad_gzip}{3.6}
\defnum{ratio-h5ad_lzf}{7.3}
\defnum{ratio-h5ad_none}{12.3}
\defnum{ratio-loom}{4.2}
\defnum{ratio-mtx_gz}{4.8}
\defnum{ratio-parquet_coo}{3.4}
\defnum{ratio-rds_gz}{3.5}
\defnum{ratio-rds_xz}{1.6}
\defnum{ratio-s1}{1.0}
\defnum{ratio-s1_pack}{1.0}
\defnum{ratio-soma}{2.9}
\defnum{ratio-tenx_h5}{2.3}
\defnum{ratio-zarr}{2.9}
\defnum{ratio-zarr3}{2.3}
\defnum{ratioBestOther}{1.7}
\defnum{ratiomax-bpcells}{3.7}
\defnum{ratiomax-csc_i32}{16.3}
\defnum{ratiomax-csc_zstd19}{2.0}
\defnum{ratiomax-h5ad_gzip}{4.3}
\defnum{ratiomax-h5ad_lzf}{11.0}
\defnum{ratiomax-h5ad_none}{21.5}
\defnum{ratiomax-loom}{6.4}
\defnum{ratiomax-mtx_gz}{6.0}
\defnum{ratiomax-parquet_coo}{4.8}
\defnum{ratiomax-rds_gz}{4.7}
\defnum{ratiomax-rds_xz}{1.8}
\defnum{ratiomax-s1}{1.0}
\defnum{ratiomax-s1_pack}{1.0}
\defnum{ratiomax-soma}{3.6}
\defnum{ratiomax-tenx_h5}{2.9}
\defnum{ratiomax-zarr}{3.7}
\defnum{ratiomax-zarr3}{2.8}
\defnum{ratiomin-bpcells}{1.9}
\defnum{ratiomin-csc_i32}{5.8}
\defnum{ratiomin-csc_zstd19}{1.3}
\defnum{ratiomin-h5ad_gzip}{2.3}
\defnum{ratiomin-h5ad_lzf}{3.8}
\defnum{ratiomin-h5ad_none}{5.8}
\defnum{ratiomin-loom}{2.0}
\defnum{ratiomin-mtx_gz}{3.0}
\defnum{ratiomin-parquet_coo}{1.7}
\defnum{ratiomin-rds_gz}{2.1}
\defnum{ratiomin-rds_xz}{1.2}
\defnum{ratiomin-s1}{1.0}
\defnum{ratiomin-s1_pack}{0.9}
\defnum{ratiomin-soma}{2.1}
\defnum{ratiomin-tenx_h5}{1.4}
\defnum{ratiomin-zarr}{1.8}
\defnum{ratiomin-zarr3}{1.5}
\defnum{redund-bpcells}{69}
\defnum{redund-csc-i32}{93}
\defnum{redund-csc-zstd19}{48}
\defnum{redund-h5ad-gzip}{74}
\defnum{redund-h5ad-lzf}{87}
\defnum{redund-h5ad-none}{93}
\defnum{redund-loom}{77}
\defnum{redund-mtx-gz}{81}
\defnum{redund-other-min}{45}
\defnum{redund-other-min-name}{rds (xz)}
\defnum{redund-parquet-coo}{72}
\defnum{redund-rds-gz}{71}
\defnum{redund-rds-xz}{45}
\defnum{redund-s1}{6}
\defnum{redund-s1-hi}{32}
\defnum{redund-s1-lo}{-8}
\defnum{redund-soma}{69}
\defnum{redund-tenx-h5}{58}
\defnum{redund-zarr}{69}
\defnum{redund-zarr3}{60}
\defnum{rel-singlet_py}{1.3.3}
\defnum{rel-singlet_r}{1.2.2}
\defnum{s1-overhead-bpn}{0.04}
\defnum{s1-overhead-pct}{0.9}
\defnum{s1AboveFloorPct}{4.7}
\defnum{s1AboveFloorPctHi}{22.7}
\defnum{s1AboveFloorPctLo}{-7.9}
\defnum{s1BpnMax}{11.04}
\defnum{s1BpnMedian}{5.27}
\defnum{s1BpnMin}{3.94}
\defnum{s1SmallestCount}{29}
\defnum{s1order-n}{22}
\defnum{s1order-ok}{all}
\defnum{s1order-rerun-pct}{66}
\defnum{s1order-x}{1.5}
\defnum{s1order-x-hi}{1.7}
\defnum{s1order-x-lo}{1.3}
\defnum{samplingN}{23}
\defnum{samplingPctHi}{94}
\defnum{samplingPctLo}{66}
\defnum{samplingPctMedian}{86}
\defnum{scale-csc_i32-max}{1.0}
\defnum{scale-csc_i32-n}{22}
\defnum{scale-csc_i32-top}{102}
\defnum{scale-h5ad_gzip-max}{1.0}
\defnum{scale-h5ad_gzip-n}{22}
\defnum{scale-h5ad_gzip-top}{30}
\defnum{scale-link-1g}{190}
\defnum{scale-mtx_gz-max}{1.7}
\defnum{scale-mtx_gz-n}{22}
\defnum{scale-mtx_gz-top}{11}
\defnum{scale-parquet_coo-max}{1.2}
\defnum{scale-parquet_coo-n}{22}
\defnum{scale-parquet_coo-top}{34}
\defnum{scale-rest-max}{1.7}
\defnum{scale-s1-lead}{5.4}
\defnum{scale-s1-max}{7.0}
\defnum{scale-s1-n}{22}
\defnum{scale-s1-top}{552}
\defnum{scale-s1codec-gbit-t1}{0.5}
\defnum{scale-s1codec-gbit-t2}{0.9}
\defnum{scale-s1codec-gbit-t4}{1.6}
\defnum{scale-s1codec-gbit-t8}{2.0}
\defnum{scale-s1codec-t1}{90}
\defnum{scale-s1codec-t2}{164}
\defnum{scale-s1codec-t4}{301}
\defnum{scale-s1codec-t8}{378}
\defnum{scale-soma-max}{3.6}
\defnum{scale-soma-n}{22}
\defnum{scale-soma-top}{46}
\defnum{scale-zarr3-max}{0.8}
\defnum{scale-zarr3-n}{22}
\defnum{scale-zarr3-top}{45}
\defnum{scaleNmatrices}{22}
\defnum{secondMax}{1.004}
\defnum{secondMin}{0.996}
\defnum{sharedBpnHi}{0.79}
\defnum{sharedBpnLo}{-0.22}
\defnum{sharedBpnMedian}{0.17}
\defnum{size-bpcells}{15.95}
\defnum{size-csc_i32}{64.28}
\defnum{size-csc_zstd19}{9.67}
\defnum{size-h5ad_gzip}{18.75}
\defnum{size-h5ad_lzf}{39.38}
\defnum{size-h5ad_none}{64.88}
\defnum{size-loom}{21.91}
\defnum{size-mtx_gz}{24.91}
\defnum{size-parquet_coo}{17.73}
\defnum{size-rds_gz}{18.38}
\defnum{size-rds_xz}{8.84}
\defnum{size-s1}{5.27}
\defnum{size-s1_pack}{5.23}
\defnum{size-soma}{14.80}
\defnum{size-tenx_h5}{11.80}
\defnum{size-zarr}{14.94}
\defnum{size-zarr3}{12.01}
\defnum{speed-bpcells}{8}
\defnum{speed-csc_i32}{99}
\defnum{speed-csc_zstd19}{73}
\defnum{speed-h5ad_gzip}{29}
\defnum{speed-h5ad_lzf}{50}
\defnum{speed-h5ad_none}{73}
\defnum{speed-loom}{3}
\defnum{speed-mtx_gz}{12}
\defnum{speed-parquet_coo}{36}
\defnum{speed-rds_gz}{19}
\defnum{speed-rds_xz}{14}
\defnum{speed-s1}{192}
\defnum{speed-soma}{33}
\defnum{speed-tenx_h5}{24}
\defnum{speed-zarr}{105}
\defnum{speed-zarr3}{62}
\defnum{speedup-mtx_gz-t4}{1.7}
\defnum{speedup-parquet_coo-t4}{1.3}
\defnum{speedup-s1-t4}{2.6}
\defnum{speedup-s1-t8}{3.4}
\defnum{speedup-soma-t4}{2.2}
\defnum{speedup-zarr3-t4}{1.1}
\defnum{sumNloom}{16}
\defnum{sumNr}{27}
\defnum{sumNread}{29}
\defnum{sumNsize}{29}
\defnum{thr-anndata_backed-local}{6{,}426}
\defnum{thr-anndata_backed-nfs}{6{,}773}
\defnum{thr-anndata_inmem-local}{192{,}548}
\defnum{thr-anndata_inmem-nfs}{193{,}563}
\defnum{thr-anndata_zarr_lazy-local}{3{,}975}
\defnum{thr-anndata_zarr_lazy-nfs}{4{,}049}
\defnum{thr-anndata_zarr_lazy-s3_0.1g}{316}
\defnum{thr-anndata_zarr_lazy-s3_10g}{3{,}238}
\defnum{thr-anndata_zarr_lazy-s3_1g}{1{,}770}
\defnum{thr-anndata_zarr_lazy-s3_1g_wan}{1{,}461}
\defnum{thr-bpcells-local}{5{,}095}
\defnum{thr-bpcells-nfs}{5{,}194}
\defnum{thr-s1_stream-local}{22{,}852}
\defnum{thr-s1_stream-nfs}{68{,}335}
\defnum{thr-s1_stream-s3_0.1g}{7{,}209}
\defnum{thr-s1_stream-s3_10g}{57{,}544}
\defnum{thr-s1_stream-s3_1g}{58{,}057}
\defnum{thr-s1_stream-s3_1g_wan}{15{,}738}
\defnum{thr-s1_stream_canonical-local}{29{,}470}
\defnum{thr-s1_stream_canonical-nfs}{56{,}041}
\defnum{thr-s1_stream_canonical-s3_0.1g}{7{,}201}
\defnum{thr-s1_stream_canonical-s3_10g}{44{,}306}
\defnum{thr-s1_stream_canonical-s3_1g}{44{,}639}
\defnum{thr-s1_stream_canonical-s3_1g_wan}{15{,}751}
\defnum{thr-s1_stream_seq-local}{76{,}114}
\defnum{thr-s1_stream_seq-nfs}{71{,}194}
\defnum{thr-s1_stream_seq-s3_0.1g}{7{,}197}
\defnum{thr-s1_stream_seq-s3_10g}{23{,}715}
\defnum{thr-s1_stream_seq-s3_1g}{23{,}750}
\defnum{thr-s1_stream_seq-s3_1g_wan}{2{,}001}
\defnum{thr-scdataset-local}{5{,}532}
\defnum{thr-scdataset-nfs}{5{,}769}
\defnum{thr-scdataset_default-local}{6{,}050}
\defnum{thr-scdataset_default-nfs}{4{,}635}
\defnum{thr-soma_ml-local}{1{,}492}
\defnum{thr-soma_ml-nfs}{1{,}501}
\defnum{thr-soma_ml-s3_0.1g}{84}
\defnum{thr-soma_ml-s3_10g}{1{,}258}
\defnum{thr-soma_ml-s3_1g}{539}
\defnum{thr-soma_ml-s3_1g_wan}{503}
\defnum{thr-zarr3_shard-local}{5{,}578}
\defnum{thr-zarr3_shard-nfs}{8{,}427}
\defnum{thr-zarr3_shard-s3_0.1g}{2{,}404}
\defnum{thr-zarr3_shard-s3_10g}{7{,}701}
\defnum{thr-zarr3_shard-s3_1g}{7{,}542}
\defnum{thr-zarr3_shard-s3_1g_wan}{1{,}408}
\defnum{threadsHeadline}{4}
\defnum{trend-floor-mnnzs}{82}
\defnum{trend-floor-vs-s1-pct}{101}
\defnum{trend-floor-x}{1.0}
\defnum{trend-n}{98}
\defnum{trend-s1-hi}{114}
\defnum{trend-s1-lo}{75}
\defnum{trend-s1-loo-hi}{114}
\defnum{trend-s1-loo-lo}{57}
\defnum{trend-s1-pct}{92}
\defnum{trend-s1-x}{1.1}
\defnum{trend-slope}{2.1}
\defnum{trend-source-pct}{59}
\defnum{trend-x90}{0.45}
\defnum{ttfm-best-other}{0.30}
\defnum{ttfm-best-other-name}{Zarr v3 sharded}
\defnum{ttfm-s1}{0.06}
\defnum{ttfm-speedup}{5}
\defnum{ttfm-wan-anndata_zarr_lazy}{0.52}
\defnum{ttfm-wan-s1_stream}{0.16}
\defnum{ttfm-wan-s1_stream_seq}{0.37}
\defnum{ver-BPCells}{0.3.1}
\defnum{ver-R}{4.4.3}
\defnum{ver-anndata}{0.12.19}
\defnum{ver-h5py}{3.16.0}
\defnum{ver-loompy}{3.0.8}
\defnum{ver-numpy}{2.4.6}
\defnum{ver-pyarrow}{25.0.0}
\defnum{ver-scanpy}{1.11.5}
\defnum{ver-scdataset}{0.3.0}
\defnum{ver-scipy}{1.17.1}
\defnum{ver-singlet}{1.3.3}
\defnum{ver-tiledbsoma}{2.3.0}
\defnum{ver-tiledbsoma_ml}{0.1.0}
\defnum{ver-torch}{2.13.0+cu129}
\defnum{ver-zarr}{2.18.7}
\defnum{ver-zstandard}{0.25.0}
\defnum{wc-hlca_core-csc_i32-mb}{4{,}345}
\defnum{wc-hlca_core-csc_i32-mnnzs}{107}
\defnum{wc-hlca_core-csc_i32-s}{10.7}
\defnum{wc-hlca_core-h5ad_gzip-mb}{9{,}097}
\defnum{wc-hlca_core-h5ad_gzip-mnnzs}{6}
\defnum{wc-hlca_core-h5ad_gzip-s}{205.1}
\defnum{wc-hlca_core-s1-mb}{30{,}817}
\defnum{wc-hlca_core-s1-mnnzs}{10}
\defnum{wc-hlca_core-s1-s}{118.9}
\defnum{wc-hlca_core-soma-mb}{17{,}144}
\defnum{wc-hlca_core-soma-mnnzs}{1}
\defnum{wc-hlca_core-soma-s}{914.9}
\defnum{wc-hlca_core-zarr-mb}{9{,}098}
\defnum{wc-hlca_core-zarr-mnnzs}{113}
\defnum{wc-hlca_core-zarr-s}{10.1}
\defnum{wc-hlca_core-zarr3-mb}{13{,}267}
\defnum{wc-hlca_core-zarr3-mnnzs}{29}
\defnum{wc-hlca_core-zarr3-s}{39.8}
\defnum{wc-pbmc10k_v3-csc_i32-mb}{96}
\defnum{wc-pbmc10k_v3-csc_i32-mnnzs}{136}
\defnum{wc-pbmc10k_v3-csc_i32-s}{0.2}
\defnum{wc-pbmc10k_v3-h5ad_gzip-mb}{479}
\defnum{wc-pbmc10k_v3-h5ad_gzip-mnnzs}{6}
\defnum{wc-pbmc10k_v3-h5ad_gzip-s}{4.1}
\defnum{wc-pbmc10k_v3-s1-mb}{1{,}054}
\defnum{wc-pbmc10k_v3-s1-mnnzs}{10}
\defnum{wc-pbmc10k_v3-s1-s}{2.5}
\defnum{wc-pbmc10k_v3-soma-mb}{2{,}708}
\defnum{wc-pbmc10k_v3-soma-mnnzs}{1}
\defnum{wc-pbmc10k_v3-soma-s}{19.3}
\defnum{wc-pbmc10k_v3-zarr-mb}{471}
\defnum{wc-pbmc10k_v3-zarr-mnnzs}{79}
\defnum{wc-pbmc10k_v3-zarr-s}{0.3}
\defnum{wc-pbmc10k_v3-zarr3-mb}{517}
\defnum{wc-pbmc10k_v3-zarr3-mnnzs}{27}
\defnum{wc-pbmc10k_v3-zarr3-s}{0.9}
\defnum{wc-tabula_muris_facs-csc_i32-mb}{549}
\defnum{wc-tabula_muris_facs-csc_i32-mnnzs}{144}
\defnum{wc-tabula_muris_facs-csc_i32-s}{1.0}
\defnum{wc-tabula_muris_facs-h5ad_gzip-mb}{1{,}396}
\defnum{wc-tabula_muris_facs-h5ad_gzip-mnnzs}{5}
\defnum{wc-tabula_muris_facs-h5ad_gzip-s}{30.4}
\defnum{wc-tabula_muris_facs-s1-mb}{4{,}182}
\defnum{wc-tabula_muris_facs-s1-mnnzs}{11}
\defnum{wc-tabula_muris_facs-s1-s}{13.5}
\defnum{wc-tabula_muris_facs-soma-mb}{9{,}312}
\defnum{wc-tabula_muris_facs-soma-mnnzs}{1}
\defnum{wc-tabula_muris_facs-soma-s}{133.4}
\defnum{wc-tabula_muris_facs-zarr-mb}{1{,}386}
\defnum{wc-tabula_muris_facs-zarr-mnnzs}{122}
\defnum{wc-tabula_muris_facs-zarr-s}{1.2}
\defnum{wc-tabula_muris_facs-zarr3-mb}{2{,}161}
\defnum{wc-tabula_muris_facs-zarr3-mnnzs}{27}
\defnum{wc-tabula_muris_facs-zarr3-s}{5.2}
\defnum{wcds-0}{pbmc10k\_v3}
\defnum{wcds-1}{tabula\_muris\_facs}
\defnum{wcds-2}{hlca\_core}
\defnum{wire-crossover-gbit}{45}
\defnum{wire-crossover-gbit-lo}{17}
\defnum{wire-crossover-n}{29}
\defnum{wire-crossover-never}{7}
\defnum{wire-gain-0p1}{11.3}
\defnum{wire-gain-1}{7.0}
\defnum{wire-gain-10}{2.0}
\defnum{wire-gain-25}{1.4}
\defnum{wire-n-0p1}{29}
\defnum{wire-n-1}{29}
\defnum{wire-n-10}{29}
\defnum{wire-n-25}{29}
\defnum{wire-wins-0p1}{29}
\defnum{wire-wins-1}{29}
\defnum{wire-wins-10}{29}
\defnum{wire-wins-25}{25}
\defnum{wk-s1_cells-local-0}{73{,}981}
\defnum{wk-s1_cells-local-2}{62{,}324}
\defnum{wk-s1_cells-local-4}{72{,}162}
\defnum{wk-s1_cells-store-0}{56{,}812}
\defnum{wk-s1_cells-store-2}{53{,}500}
\defnum{wk-s1_cells-store-4}{59{,}131}
\defnum{wk-scdataset-local-0}{4{,}254}
\defnum{wk-scdataset-local-2}{8{,}690}
\defnum{wk-scdataset-local-4}{15{,}648}
\defnum{wk-scdataset-store-0}{6{,}434}
\defnum{wk-scdataset-store-2}{9{,}401}
\defnum{wk-scdataset-store-4}{17{,}216}

\newcommand{\gen}[1]{generated/#1}   %

\newcommand{\sone}{\texttt{.s1}}
\definecolor{sone}{HTML}{0E8C7E}   %
\definecolor{gen}{HTML}{6B7C78}    %
\definecolor{dom}{HTML}{C2410C}
\definecolor{dl}{HTML}{B42318}     %
\definecolor{dec}{HTML}{B45309}    %
\definecolor{tens}{HTML}{7C5CFF}   %
\definecolor{ink2}{HTML}{2B3F3C}   %
\definecolor{c-s1}{HTML}{0E8C7E}
\definecolor{c-h5ad_none}{HTML}{9BA3A1}
\definecolor{c-h5ad_lzf}{HTML}{9BA3A1}
\definecolor{c-h5ad_gzip}{HTML}{9BA3A1}
\definecolor{c-tenx_h5}{HTML}{9BA3A1}
\definecolor{c-loom}{HTML}{9BA3A1}
\definecolor{c-zarr}{HTML}{9BA3A1}
\definecolor{c-zarr3}{HTML}{9BA3A1}
\definecolor{c-soma}{HTML}{9BA3A1}
\definecolor{c-bpcells}{HTML}{9BA3A1}
\definecolor{c-parquet_coo}{HTML}{9BA3A1}
\definecolor{c-mtx_gz}{HTML}{9BA3A1}
\definecolor{c-csc_i32}{HTML}{9BA3A1}
\definecolor{c-csc_zstd19}{HTML}{9BA3A1}
\definecolor{c-rds_gz}{HTML}{9BA3A1}
\definecolor{c-rds_xz}{HTML}{9BA3A1}
\def\otherformats{h5ad_none,h5ad_lzf,h5ad_gzip,tenx_h5,loom,zarr,zarr3,soma,bpcells,parquet_coo,mtx_gz,csc_i32,csc_zstd19,rds_gz,rds_xz}

\pgfplotsset{
  table/col sep=tab,
  discard if not/.style 2 args={x filter/.append code={\edef\tempa{\thisrow{#1}}\edef\tempb{#2}\ifx\tempa\tempb\else\fi}},
  discard if not y/.style 2 args={y filter/.append code={\edef\tempa{\thisrow{#1}}\edef\tempb{#2}\ifx\tempa\tempb\else\fi}},
  every axis/.append style={font=\sffamily\scriptsize, label style={font=\sffamily\scriptsize},
    axis line style={ink2!85}, every tick/.style={ink2!85},
    /pgf/number format/assume math mode=true,   %
    tick label style={font=\sffamily\tiny}, title style={font=\sffamily\small\bfseries, align=left}},
}
\pgfplotstableset{col sep=tab, empty cells with={--}, every head row/.style={before row=\toprule, after row=\midrule},
  every last row/.style={after row=\bottomrule}}

\usepackage{caption}
\usepackage[nocompress]{cite}
\usepackage[colorlinks=true,linkcolor=blue!50!black,citecolor=blue!50!black,urlcolor=blue!50!black]{hyperref}
\usepackage{placeins}
\usepackage{pdfpages}

\newcommand{\IEEEPARstart}[2]{#1#2}   %
\newcommand{\para}[1]{\par\smallskip\noindent\textbf{#1.}\ }

\title{Fewer Bits, Faster Cells: An AI-Ready Single-Cell Count Format Near the Limits of Size and Speed}
\author{Zachary J.\ DeBruine\\[2pt]
  \small Department of Information Sciences and Technology, College of Computing\\
  \small Grand Valley State University, Allendale, MI, USA\\
  \small Correspondence: \href{mailto:debruinz@gvsu.edu}{debruinz@gvsu.edu}}
\date{\small\itshape This work has been submitted to the IEEE for possible publication. Copyright may be transferred\
without notice, after which this version may no longer be accessible.}

\begin{document}
\maketitle

\begin{abstract}
The Gene Expression Omnibus holds sequencing data from more than three billion cells. Models train on millions of cells
streamed from cloud storage, and AI agents fetch and analyze public data themselves; both spend much of their time
decoding count matrices. We measured how few bits counts need and how fast they decode, then built \sone{} to approach
both. A \sone{} dataset is a manifest of content-addressed sample files, each indexed by blocks of cells, so a reader
fetches only needed cells by HTTP range request. Within a block, each cell becomes small gene steps and small counts,
coded by rANS in 32 SIMD lanes. On \nm{nMatrices} public matrices, \sone{} files were always smallest,
\nm{ratioBestOther} times smaller than the best alternative and within a median of \nm{redund-s1}\% of the best of four
cross-validated count models. Read cold on four cores, \sone{} was fastest on \nm{dec-s1-fastest-count} of
\nm{dec-paired-n} matrices; from a cloud object store it delivered a first PyTorch minibatch in under a second and
streamed cells tens of times faster than AnnData Zarr, though per core its decoder is slower than byte-oriented codes.
\sone{} brings single-cell count matrices near the limits of size and speed.

\end{abstract}

\section{Introduction}
\label{sec:intro}

\IEEEPARstart{H}{ow} many bits does a single cell need? The Gene Expression Omnibus~\cite{barrett2013geo} now holds sequencing data from more than three billion cells~\cite{seqout}, reference atlases serve tens of
millions~\cite{svensson2018exponential,sikkema2023integrated,czi2025cellxgene}, a single perturbation screen has reached a
hundred million~\cite{zhang2025tahoe}, and machine learning models are trained by streaming such collections from cloud
storage, minibatch by minibatch, many times over~\cite{lopez2018deep,theodoris2023transfer,cui2024scgpt}. AI agents,
too, now find, fetch and analyze public data on their own, deciding after each result what to fetch next. Every one of
those minibatches and fetches crosses a network. When it does, the bits each cell takes and the round trips needed to find
it, not the model or the processor, set how fast training runs, what each epoch costs, and whether an agent can answer
within a conversation or must wait minutes for each step. AI-ready data, we argue, is not just a matter of systematic
annotation but also of how quickly a model can get the cells it needs.

Today's formats spend those bits generously. AnnData~\cite{virshup2024anndata}, the 10x Genomics HDF5 file, loom, Zarr and
TileDB-SOMA~\cite{tiledbsoma} store whole-number counts as generic arrays and hand them to compressors such as gzip or
zstd, which see only bytes. Yet count matrices are anything but arbitrary. Most non-zero counts are exactly one; a cell's
sequencing depth sets the expected count of every gene in it; and if genes are numbered from most to least often
detected, the positions of a cell's non-zero entries become a short list of small steps. Properties like these, specific
to the data, are what let CRAM replace gzip for sequencing reads with models of the reads
themselves~\cite{bonfield2022cram}.

A model of the counts can shrink a file, but a smaller file helps only if it can be decoded as fast as the link delivers
it. So we asked two questions together: how few bits can a lossless code spend on single-cell counts, and how fast can a
code that small be decoded? Here we measure both limits on \nm{nMatrices} public matrices and introduce \sone, an open
format built to approach them (Fig.~\ref{fig:how}), read and written from Python, R and C++ by the \texttt{singlet}
package. We compare it with the formats in use today on file size, read speed, delivery over networks to training
loaders and the cost of writing, and ask how close it comes to the best count models and integer codes. The codec was
developed iteratively with Claude 5.5-generation models (Anthropic), with every candidate change measured against these
benchmarks.

\input{figures/fig2_how}

\section{Related work}
\label{sec:related}

\para{Storing count matrices}On disk, almost every single-cell toolkit stores the compressed sparse column (CSC) layout of
its in-memory matrices~\cite{bates2024matrix,virtanen2020scipy}: 32-bit row indices and 32- or 64-bit values, 64 to 96
bits per non-zero, however small the counts are. Matrix Market~\cite{boisvert1997matrix} writes them as text; the 10x HDF5
file~\cite{zheng2017massively,tenx_h5}, loom~\cite{loompy} and AnnData~\cite{virshup2024anndata} (in HDF5~\cite{hdf5} or
Zarr~\cite{zarr}) store chunked arrays, compressed by byte-level filters such as gzip, LZF, Blosc or
zstd~\cite{deutsch1996deflate,collet2021zstd}. Formats built for scale add structure: TileDB-SOMA~\cite{papadopoulos2016tiledb,tiledbsoma}
serves the CELLxGENE Census~\cite{czi2025cellxgene}, BPCells~\cite{parks2025bpcells} bit-packs deltas and values for
streaming reads, and Parquet~\cite{parquet} distributes the largest training corpora~\cite{tahoe100m_hf}. Our earlier VCSC
and IVCSC layouts store each distinct value of a column once and delta-encode and byte-pack its row indices, shrinking
single-cell matrices several-fold below CSC in memory~\cite{ruiter2024vcsc,wolfgang2024vcsc}. None of these uses an entropy coder with a
model of the counts.

\para{Compressing integers}Inverted indexes face the same problem as CSC row indices: sorted integer lists with small gaps.
Byte- and bit-aligned codes~\cite{lemire2018stream,lemire2015decoding} decode billions of integers per second because they
ignore the distribution of the values; entropy coders spend close to $-\log_2 p$ bits per symbol~\cite{cover2006elements}
at a higher cost per symbol. Asymmetric numeral systems~\cite{duda2013asymmetric} with interleaved states decode several
symbols at once on SIMD units~\cite{giesen2014interleaved}, and ANS with contexts closes much of the gap between fast and
small codes for inverted indexes~\cite{moffat2017ans,moffat2020large,pibiri2021techniques}, the closest precedent for
\sone.

\para{Models of genomic data}CRAM~3.1 replaced BAM's gzip blocks with per-field models and 32-way interleaved
rANS~\cite{bonfield2022cram}; benchmarks of read compressors found that how each field is modeled matters more than the
back-end coder~\cite{numanagic2016comparison,hernaez2019genomic}, and genotype matrices have compressors of their
own~\cite{danek2018gtc,lan2021genozip}. For counts, UMI data are close to Poisson samples of a cell's molecules given its
depth~\cite{townes2019feature,kim2020demystifying}, with a negative binomial for biological
variation~\cite{svensson2020droplet,hafemeister2019normalization} and heavy-tailed expression across
genes~\cite{furusawa2003zipf}. These models say what a coder can exploit, and which bits no lossless code can remove.

\para{Feeding models}Training draws random minibatches of cells many times over. scDataset fetches blocks of contiguous
cells and shuffles them in a buffer~\cite{dascenzo2025scdataset}, the Census provides a loader over
TileDB-SOMA~\cite{tiledbsomaml}, and cloud-native formats such as Zarr cut round trips, each of which waits tens of
milliseconds, with independently addressable chunks~\cite{abernathey2021cloud,durner2023exploiting}. These loaders
optimize access over existing encodings; \sone{} changes the encoding.

\section{The \sone{} format}
\label{sec:format}\label{sec:how}

Fig.~\ref{fig:how} shows the format from a whole dataset down to individual bits; the full specification is a separate
supplementary file. A dataset is a small manifest that lists one file per sample, each named by a cryptographic hash of
its contents, so a link always refers to exactly the same bytes and anyone can check them (Fig.~\ref{fig:how}a).
Information shared by many samples, such as the gene names of a genome annotation, is stored once and downloaded once
(Fig.~\ref{fig:how}b). Table~\ref{tab:props} compares these properties with those of other formats.

\para{Blocks for partial reads}How does a reader get a few hundred cells out of a remote file without reading the rest?
Each count matrix starts with a small index that says where every block of consecutive cells lives in the file, and each
block decodes on its own (Fig.~\ref{fig:how}c). A reader fetches the index once and then only the blocks it needs, with one
request per run of blocks, from a local disk, a web server or a cloud bucket alike. Because every block is located before
any is read, all the requests of a minibatch can be sent at once.

\para{A model of the counts}Inside a block, genes are numbered from most to least frequently detected, so each cell's
non-zero entries become a sequence of small steps and small counts, most of them ones. Each entry becomes one short
symbol, and its probability is looked up in a table chosen by two things the reader already knows: how many entries the
cell has, and how far along the gene list it is (Fig.~\ref{fig:how}d). An rANS entropy coder~\cite{duda2013asymmetric}
then spends close to the minimum number of bits on each symbol. The tables are fixed for the whole matrix, so decoding is
a few table look-ups per entry, and 32 coders run side by side so that a processor with AVX2 decodes eight to sixteen
symbols at once. Writing a file ends with a full decode that must reproduce the input exactly.

\input{figures/fig1_wow}
\begin{table*}[tbp]
\centering
\caption{Properties beyond size and speed, as each format is specified}
\label{tab:props}
\footnotesize
\begin{tabularx}{\linewidth}{@{}>{\raggedright}p{2.7cm} >{\raggedright}X >{\raggedright}X c >{\raggedright}p{3.3cm} c@{}}
\toprule
Format & Reads in part over HTTP & Integrity & Content hash & Several matrices + cell table & Integers \tabularnewline
\midrule
\textbf{\sone} & yes: block index in the prefix, one range per run of cells & whole object: named by its SHA-256 prefix; per read: header CRC-32 and the entropy coder's end-state check per block (no per-block checksum) & yes & yes, plus recipes and shared packs & yes \tabularnewline
h5ad, 10x HDF5, loom & with chunked datasets and an HDF5 range driver & Fletcher-32 per chunk (opt.) & no & yes (h5ad, loom) & no \tabularnewline
AnnData Zarr & yes: one object per chunk & CRC32C codec (opt., Zarr v3) & no & yes & no \tabularnewline
TileDB-SOMA & yes, through the TileDB library & checksum filters (opt.) & no & yes & no \tabularnewline
Parquet COO & yes: row groups and pages & page CRC-32 (opt.) & no & no & no \tabularnewline
BPCells & no (local directory) & no & no & no & no \tabularnewline
rds, MTX.gz & no (whole file) & gzip/xz stream checksums & no & no (rds: one object) & no \tabularnewline
\bottomrule
\end{tabularx}
\par\vspace{3pt}
\begin{minipage}{\linewidth}\scriptsize
Reads in part over HTTP: some cells by range request from plain storage, with no server software. Integrity: checks a
reader can apply to the bytes. Content hash: a hash of the decoded matrix (its values, gene identifiers and barcodes) that does not depend on how it is encoded, so two files can be checked to hold the same data without comparing them byte for byte. Integers: the
format or its writer rejects matrices that are not non-negative integer counts. opt.: an option writers rarely enable.
\end{minipage}
\end{table*}

\para{Stored gene order}A reader receives each cell's entries in the stored, frequency-sorted gene order, with one
permutation of the genes for the whole matrix. Returning them in the source order would mean sorting every cell's entries,
which costs \nm{s1order-x} times the decoding time on one core; a training loader instead applies the permutation once, to
its gene vocabulary, and matrices from many studies are mapped onto a shared gene axis the same way. All results here read
\sone{} in its stored order.

\section{Results}
\label{sec:results}

\subsection{\sone{} files are the smallest on every matrix}

How much smaller can a lossless file be than the formats in use today? Across \nm{nMatrices} matrices, \sone{} produced
the smallest file every time (Fig.~\ref{fig:wow}b, Table~\ref{tab:main}): a median of \nm{cr-s1} times smaller than
uncompressed CSC arrays, \nm{ratio-h5ad_gzip} times smaller than gzip-compressed AnnData, the most common way single-cell
data are shared, and \nm{ratioBestOther} times smaller than the best alternative on each matrix. The gain does not come
from a stronger compressor: zstd at its strongest level, and a sharded Zarr layout with \sone's block size, both left files
about twice as large. It comes from describing the counts. Measured against the best count model we evaluated, three
quarters of a gzip-compressed AnnData file lies above that model's code length, and at least \nm{redund-other-min}\% of
every other format; for \sone{} the median is \nm{redund-s1}\%, and the tables, block index and headers it stores beside
the coded counts take \nm{s1-overhead-pct}\% of the file (Supplementary Tables~S3
and~S11).

\begin{table*}[tbp]
\centering
\caption{Every format on the same \nm{sumNsize} matrices}
\label{tab:main}
\scriptsize\setlength{\tabcolsep}{3.5pt}
\begin{adjustbox}{max width=\linewidth}%
\pgfplotstabletypeset[
  string type,
  columns={format,bits,rel,cr,smallest,read,fastest,warm,fastestw,read1,fastest1,redund},
  every head row/.style={before row={\toprule
    & \multicolumn{4}{c}{Size} & \multicolumn{4}{c}{Read rate, four cores} & \multicolumn{2}{c}{One core, cold} & \\
    \cmidrule(lr){2-5}\cmidrule(lr){6-9}\cmidrule(lr){10-11}}, after row=\midrule},
  every last row/.style={after row=\bottomrule},
  columns/format/.style={column name=Format, column type=l},
  columns/bits/.style={column name={Bits per non-zero}, column type=r},
  columns/rel/.style={column name={Size $\div$ \sone}, column type=r},
  columns/cr/.style={column name={Compression}, column type=r},
  columns/smallest/.style={column name={Smallest}, column type=r},
  columns/read/.style={column name={Cold}, column type=r},
  columns/fastest/.style={column name={Fastest}, column type=r},
  columns/warm/.style={column name={Warm}, column type=r},
  columns/fastestw/.style={column name={Fastest}, column type=r},
  columns/read1/.style={column name={Read rate}, column type=r},
  columns/fastest1/.style={column name={Fastest}, column type=r},
  columns/redund/.style={column name={Above model}, column type=r},
]{\gen{tab_main.tsv}}%
\end{adjustbox}
\par\vspace{3pt}
\begin{minipage}{\linewidth}\scriptsize
Bits per non-zero: median (interquartile range) over matrices, for the whole file with gene identifiers and barcodes.
Size $\div$ \sone: median over matrices of the file's size relative to the \sone{} file of the same matrix; every ratio
in this paper is a median of per-matrix ratios. Compression: the same for uncompressed CSC arrays with 32-bit indices and
values relative to the file. Read rate: million non-zeros per second into an in-memory sparse matrix as read by each
format's library (Supplementary Table~S1), median (interquartile range); cold, from the node's spinning
disk after dropping the page cache; warm, from the page cache. Fastest: matrices on which the format read fastest; no
\sone{} win was by less than 3\%, the spread of repeated cold reads. One core: the \nm{dec-paired1-n} matrices measured
on one core for every format. \sone{} is read in its stored gene order; the indented row reads it in the source gene
order, ranked against the other formats alone. Above model: the share of the file above the best of four
cross-validated count models (Section~\ref{sec:floor}), $1-L/S$, where $S$ is the file's size and $L$ that model's code
length on the same matrix, which excludes the model's own parameters; median over matrices. R formats hold the
\nm{sumNr} matrices below $2^{31}$ non-zeros and loom the \nm{sumNloom} it can store densely.
\end{minipage}
\end{table*}

\subsection{Smaller files that are also faster to read}

A smaller file usually costs more time to decompress. Not here: read from a cold file on the node's disk into an
in-memory sparse matrix on four cores, fewer than a current laptop has, \sone{} was the fastest format on
\nm{dec-s1-fastest-count} of \nm{dec-paired-n} matrices, each time by more than the 3\% spread of repeated reads, and the
only one that was both small and fast (Fig.~\ref{fig:wow}c--d; Supplementary Table~S4). Its lead over the
fastest other format was a median of \nm{dec-lead} times per matrix (95\% bootstrap interval
\nm{dec-lead-lo}--\nm{dec-lead-hi}). These rates are those of each format's library (Supplementary
Table~S1), so they compare readers as much as formats, and they depend on where the file lies: from the
page cache, where the disk no longer limits uncompressed arrays, CSC arrays read fastest on \nm{dec-warm-leader-wins} of
\nm{dec-warm-n} matrices (\nm{dec-warm-leader-rate} against \nm{dec-s1-warm} million non-zeros per second for \sone;
Table~\ref{tab:main}). \sone{} also returns each cell's genes in its stored order (Section~\ref{sec:format}); asked for
the source order, it was still the fastest cold read on \nm{dec-s1src-fastest} of \nm{dec-paired-n} matrices, by a median
of \nm{dec-lead-src} times (\nm{dec-lead-src-lo}--\nm{dec-lead-src-hi}). The advantage comes from parallel decoding. On one core \sone{} read \nm{dec-s1-t1} million non-zeros per second, third behind uncompressed
CSC arrays and AnnData Zarr (Table~\ref{tab:main}): its decoder spends more time per entry than byte-oriented codes, but
every block decodes on its own core. Most formats barely use more cores: from 1 to \nm{core-max} cores TileDB-SOMA read
\nm{scale-soma-max} times faster and no other reader we tested more than \nm{scale-rest-max} times, while \sone{} read
\nm{scale-s1-max} times faster, \nm{scale-s1-top} million non-zeros per second, \nm{scale-s1-lead} times the next format
(Fig.~\ref{fig:wow}g).

\subsection{\sone{} delivers the most cells over a network link}
\label{sec:network}

What does a smaller file buy when the data come over a network? For a format storing $b$ bits per non-zero entry and
decoding $D$ entries per second, a link of bandwidth $B$ delivers
\begin{equation}
R_{\mathrm{eff}} \;=\; \left(\frac{b}{B} + \frac{1}{D}\right)^{-1}\ \text{non-zero entries per second},
\label{eq:reff}
\end{equation}
conservatively, since a reader that overlaps transfer and decoding does better. A reader runs \emph{at the speed of the
network} when the link, not the decoder, is the limit.

\begin{figure*}[tbp]
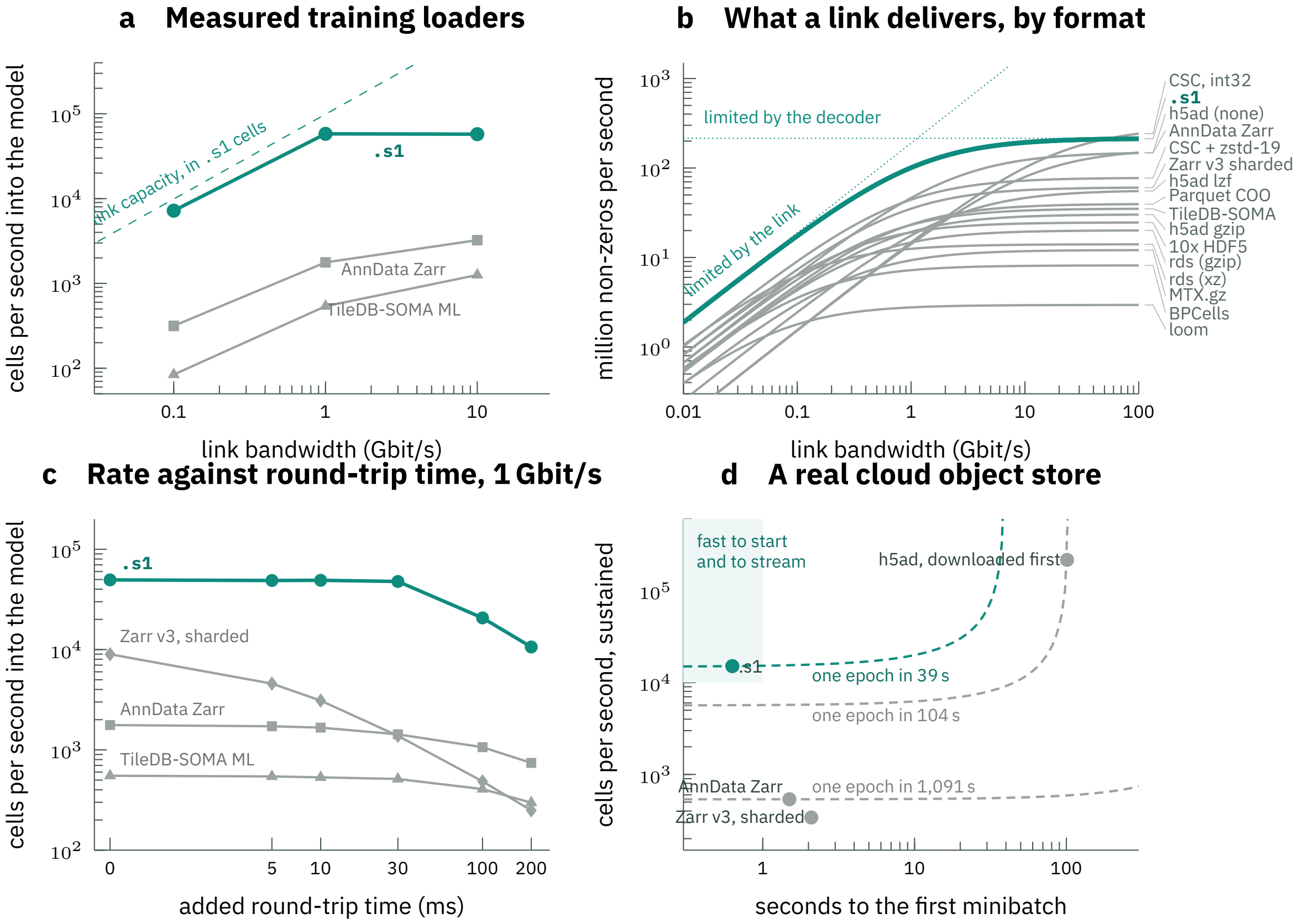

\centering
\pgfmathsetlengthmacro{\netW}{0.33\linewidth}   %
\pgfmathsetlengthmacro{\netH}{0.24\linewidth}   %
\pgfmathsetlengthmacro{\netG}{1.6cm}            %
\pgfmathsetlengthmacro{\netV}{1.5cm}            %
\begin{tikzpicture}
\pgfplotsset{netax/.style={scale only axis, width=\netW, height=\netH, axis x line*=bottom, axis y line*=left}}
\begin{axis}[netax, name=nb, at={(0,0)}, anchor=north west,
  title={a\quad Measured training loaders},
  xmode=log, ymode=log, xmin=0.03, xmax=30, ymin=50, ymax=400000,
  xlabel={link bandwidth (Gbit/s)}, ylabel={cells per second into the model}, xtick={0.1,1,10}, xticklabels={0.1,1,10}]
\addplot[c-s1, very thick, mark=*, mark size=1.8pt, discard if not={loader}{s1_stream}] table[x=gbit, y=cells_per_s] {\gen{fignet_loaders.tsv}}
  node[pos=0.75, anchor=north, font=\sffamily\tiny\bfseries, text=c-s1!85!black, inner sep=3pt] {\sone};
\addplot[c-zarr, thick, mark=square*, mark size=1.4pt, discard if not={loader}{anndata_zarr_lazy}] table[x=gbit, y=cells_per_s] {\gen{fignet_loaders.tsv}}
  node[pos=0.75, anchor=north, font=\sffamily\tiny, text=c-zarr!70!black, inner sep=3pt] {AnnData Zarr};
\addplot[c-soma, thick, mark=triangle*, mark size=1.6pt, discard if not={loader}{soma_ml}] table[x=gbit, y=cells_per_s] {\gen{fignet_loaders.tsv}}
  node[pos=0.75, anchor=north, font=\sffamily\tiny, text=c-soma!70!black, inner sep=3pt] {TileDB-SOMA ML};
\addplot[c-s1, dashed, no marks] table[x=gbit, y=net] {\gen{fignet_ceilings.tsv}}
  node[pos=0.2, sloped, above, font=\sffamily\tiny, text=c-s1] {link capacity, in \sone{} cells};
\end{axis}
\begin{axis}[netax, name=na, at={($(nb.north east)+(\netG,0)$)}, anchor=north west,
  title={b\quad What a link delivers, by format},
  xmode=log, ymode=log, xmin=0.01, xmax=100, ymin=0.3, ymax=1500,
  xlabel={link bandwidth (Gbit/s)}, ylabel={million non-zeros per second},
  xtick={0.01,0.1,1,10,100}, xticklabels={0.01,0.1,1,10,100}, every axis plot/.append style={no marks}, clip mode=individual,
  after end axis/.code={\input{\gen{fignet_labels.tex}}}]   %
\addplot[c-s1, line width=1.6pt] table[x=gbit, y=s1] {\gen{fignet_curves.tsv}};
\addplot[c-zarr, thick] table[x=gbit, y=zarr] {\gen{fignet_curves.tsv}};
\addplot[c-zarr3, thick] table[x=gbit, y=zarr3] {\gen{fignet_curves.tsv}};
\addplot[c-soma, thick] table[x=gbit, y=soma] {\gen{fignet_curves.tsv}};
\addplot[c-h5ad_gzip, thick] table[x=gbit, y=h5ad_gzip] {\gen{fignet_curves.tsv}};
\addplot[c-csc_i32, thick] table[x=gbit, y=csc_i32] {\gen{fignet_curves.tsv}};
\addplot[c-csc_zstd19, thick] table[x=gbit, y=csc_zstd19] {\gen{fignet_curves.tsv}};
\addplot[c-tenx_h5, thick] table[x=gbit, y=tenx_h5] {\gen{fignet_curves.tsv}};
\addplot[c-bpcells, thick] table[x=gbit, y=bpcells] {\gen{fignet_curves.tsv}};
\addplot[c-parquet_coo, thick] table[x=gbit, y=parquet_coo] {\gen{fignet_curves.tsv}};
\addplot[c-rds_xz, thick] table[x=gbit, y=rds_xz] {\gen{fignet_curves.tsv}};
\addplot[c-rds_gz, thick] table[x=gbit, y=rds_gz] {\gen{fignet_curves.tsv}};
\addplot[c-mtx_gz, thick] table[x=gbit, y=mtx_gz] {\gen{fignet_curves.tsv}};
\addplot[c-loom, thick] table[x=gbit, y=loom] {\gen{fignet_curves.tsv}};
\addplot[c-h5ad_lzf, thick] table[x=gbit, y=h5ad_lzf] {\gen{fignet_curves.tsv}};
\addplot[c-h5ad_none, thick] table[x=gbit, y=h5ad_none] {\gen{fignet_curves.tsv}};
\addplot[c-s1, line width=1.6pt, forget plot] table[x=gbit, y=s1] {\gen{fignet_curves.tsv}};   %
\addplot[c-s1, densely dotted, forget plot] table[x=gbit, y=s1_net] {\gen{fignet_curves.tsv}}
  node[pos=0.22, sloped, above, font=\sffamily\tiny, text=c-s1] {limited by the link};
\addplot[c-s1, densely dotted, forget plot] table[x=gbit, y=s1_dec] {\gen{fignet_curves.tsv}}
  node[pos=0.02, anchor=south west, font=\sffamily\tiny, text=c-s1] {limited by the decoder};
\end{axis}
\begin{axis}[netax, name=nc, at={($(nb.south west)+(0,-\netV)$)}, anchor=north west,
  title={c\quad Rate against round-trip time, 1\,Gbit/s},
  xmode=log, ymode=log, xmin=0.4, xmax=260, ymin=100, ymax=2e5,
  xtick={0.5,5,10,30,100,200}, xticklabels={0,5,10,30,100,200}, ytick={1e2,1e3,1e4,1e5},
  xlabel={added round-trip time (ms)}, ylabel={cells per second into the model}, clip=false]
\addplot[c-s1, very thick, mark=*, mark size=1.6pt] table[x=rtt, y=s1_stream_cps] {\gen{fignet_rtt.tsv}}
  node[pos=0, anchor=south west, font=\sffamily\tiny\bfseries, text=c-s1!85!black, inner sep=3pt] {\sone};
\addplot[c-zarr, thick, mark=square*, mark size=1.3pt] table[x=rtt, y=anndata_zarr_lazy_cps] {\gen{fignet_rtt.tsv}}
  node[pos=0, anchor=south west, font=\sffamily\tiny, text=c-zarr!70!black, inner sep=3pt] {AnnData Zarr};
\addplot[c-zarr3, thick, mark=diamond*, mark size=1.8pt] table[x=rtt, y=zarr3_shard_cps] {\gen{fignet_rtt.tsv}}
  node[pos=0, anchor=south west, font=\sffamily\tiny, text=c-zarr3!70!black, inner sep=3pt] {Zarr v3, sharded};
\addplot[c-soma, thick, mark=triangle*, mark size=1.6pt] table[x=rtt, y=soma_ml_cps] {\gen{fignet_rtt.tsv}}
  node[pos=0, anchor=south west, font=\sffamily\tiny, text=c-soma!70!black, inner sep=3pt] {TileDB-SOMA ML};
\end{axis}
\begin{axis}[netax, name=nd, at={($(na.south west)+(0,-\netV)$)}, anchor=north west,
  title={d\quad A real cloud object store},
  xmode=log, ymode=log, xmin=0.3, xmax=300, ymin=150, ymax=6e5,
  xlabel={seconds to the first minibatch}, ylabel={cells per second, sustained}, xtick={1,10,100}, xticklabels={1,10,100},
  lbl/.style={nodes near coords, point meta=explicit symbolic, visualization depends on={value \thisrow{anchor}\as\lblanchor},
    every node near coord/.append style={font=\sffamily\tiny, anchor=\lblanchor, text=ink2, inner sep=2pt}}]
\fill[c-s1!7] (axis cs:0.3,1e4) rectangle (axis cs:1,6e5);
\node[font=\sffamily\tiny, text=c-s1!80!black, anchor=north west, align=left] at (axis cs:0.31,5.5e5) {fast to start\\and to stream};
\addplot[c-s1, densely dashed, thick, no marks, discard if not={curve}{s1}] table[x=first, y=cps] {\gen{figr2_epoch.tsv}};
\addplot[c-h5ad_gzip, densely dashed, thick, no marks, discard if not={curve}{h5ad}] table[x=first, y=cps] {\gen{figr2_epoch.tsv}};
\addplot[c-zarr, densely dashed, thick, no marks, discard if not={curve}{zarr}] table[x=first, y=cps] {\gen{figr2_epoch.tsv}};
\input{\gen{figr2_epoch_labels.tex}}
\pgfplotsinvokeforeach{h5ad_gzip,zarr,zarr3,s1}{
  \addplot[only marks, lbl, mark=*, mark size=2.2pt, c-#1, discard if not={fmt}{#1}] table[x=first, y=cps, meta=label] {\gen{figr2.tsv}};
}
\end{axis}
\end{tikzpicture}
\caption{\textbf{\sone{} delivers the most cells over every link up to 1\,Gbit/s on four cores, including from a real
cloud object store.} Every loader decodes what it fetches into PyTorch sparse tensors; \sone{} in teal, every other format in gray.
\textbf{(a)} Cells per second delivered into a PyTorch model from \nm{fig1b-dataset} through an emulated object store at
three link speeds (1\,ms latency); dashed, the link's capacity in \sone{} cells.
\textbf{(b)} Non-zeros a link of a given bandwidth delivers in each format, from its median size and decode rate on
\nm{threadsHeadline} cores (Eq.~\ref{eq:reff}). Each curve rises with the link until the decoder becomes the limit;
\sone{} carries the most non-zeros over every link up to about \nm{wire-crossover-gbit}\,Gbit/s, where uncompressed arrays
catch up.
\textbf{(c)} The same store at 1\,Gbit/s with a round-trip delay added to every request, \nm{ns-dataset}. The round trip
is the time from sending a request to receiving the first byte of its answer, set by distance and the storage service, not
by computing: a few milliseconds within a data center, tens of milliseconds from cloud storage over the internet. A loader
that waits for one request before sending the next pays it on every request; \sone{} with the \texttt{singlet}
\nm{rel-singlet_py} defaults keeps 32 range requests in flight and requests the next four minibatches ahead.
\textbf{(d)} Cloudflare R2 read over the public internet from a cluster node (about \nm{r2-hlca_core-rtt}\,ms per
request), \nm{fig1b-dataset}, median of three seeds; the h5ad file is downloaded whole before the first minibatch. Dashed:
loaders on a line deliver one epoch (\nm{r2-epoch-cells} cells) in the same time, through the \sone{}, downloaded h5ad and
AnnData Zarr points; the downloaded file catches up with \sone{} only after about \nm{r2-epoch-crossover} epochs, if it fits
in memory. Costs per
epoch: Supplementary Table~S7; latency distributions, round trips and block size: Supplementary
Fig.~S1.}
\label{fig:net}
\end{figure*}

On four cores the \sone{} decoder handles about as many entries per second (\nm{net-s1-mnnzs} million) as a 1\,Gbit/s
link carries in \sone{} form (\nm{net-s1-at-1g} million), and the same link carries about twelve times as many entries as
it would as uncompressed arrays (Fig.~\ref{fig:net}b). Without AVX2, as on ARM processors, the portable decoder reads
\nm{codec_cpp-native-scalar-t1} million entries per second per core instead of \nm{codec_cpp-native-avx2-t1}, so the same
link needs about twice as many cores. Faster links need more cores: on a
whole node, \sone{} kept up with a median of \nm{core-8-gbit}\,Gbit/s on 8 cores, \nm{core-16-gbit}\,Gbit/s on 16 and
\nm{core-44-gbit}\,Gbit/s on \nm{core-max} (\nm{core-n} matrices). Beyond about 32 cores the gain flattened, so much faster
links would need a faster decoder rather than more cores.

Do these rates hold in a real training loop? Every loader we measured delivers decoded data: the clock stops when the
cells have arrived and been decompressed into PyTorch sparse tensors. Reading 512-cell minibatches from an object store
at 1\,Gbit/s, the \sone{} loader returned its first minibatch in \nm{mb3-s1_stream-first}\,s and each later one in about
\nm{mb3-s1_stream-batch}\,ms, against \nm{mb3-zarr3_shard-batch}\,ms for sharded Zarr and
\nm{mb3-anndata_zarr_lazy-batch}\,ms for AnnData Zarr (Fig.~\ref{fig:wow}e--f; Supplementary
Table~S5). It used \nm{linkuse-s3_1g}\% of the link and delivered as many cells at 10\,Gbit/s: the
decoder alone reaches \nm{net-ds-decoder-cells} cells per second from memory, so the rest of the loader, its requests and
the tensors it builds on the same four cores, sets the rate. The loaders of AnnData and TileDB-SOMA delivered thirty to a
hundred times fewer cells (Fig.~\ref{fig:net}a; Supplementary Table~S8). The competing loaders were set
up for this workload: sharded Zarr v3 stored the matrix in chunks of \sone's block size and fetched all of a minibatch's
slices at once with up to 64 requests in flight, and TileDB-SOMA ML used its own prefetching reader with as many I/O and
compute threads as cores (Supplementary Section~S3). Latency matters as much as bandwidth. Each request waits a round trip, the time for the request
to reach the storage service and the first byte of its answer to come back, which depends on distance and the service,
not on the reader's processor; cloud storage adds tens of milliseconds to each, and a format that needs several
requests in a row per minibatch pays it several times (Supplementary Table~S6). Because the
index locates every block before any is read, the \sone{} reader sends all of a minibatch's requests at once and requests
the next minibatches while one decodes: with the \texttt{singlet} defaults it kept \nm{ns-s1_stream-cps-30} cells per
second at 30\,ms per round trip, against \nm{ns-s1_stream-cps-0} with no added delay, while sharded Zarr fell from
\nm{ns-zarr3_shard-cps-0} to \nm{ns-zarr3_shard-cps-30} (Fig.~\ref{fig:net}c).

Would it be faster to download the whole file first? On Cloudflare R2, read over the public internet, the first \sone{}
minibatch of a 580,000-cell lung atlas arrived in under a second, while downloading the gzip-compressed AnnData file took
well over a minute (Fig.~\ref{fig:net}d). Streaming \sone{} delivered a whole epoch in \nm{r2-epoch-s1}\,s, against
\nm{r2-epoch-h5ad}\,s to download the AnnData file and read it from memory; the downloaded copy catches up only after about
\nm{r2-epoch-crossover} epochs, and only if it fits in memory. Because \sone{} moves fewer bytes in fewer requests, an epoch
of random minibatches would also cost about twenty times less in transfer and request fees than with AnnData Zarr
(Supplementary Table~S7).

\subsection{How close is \sone{} to the best models and codes?}
\label{sec:floor}

\input{figures/fig3_floor}

How much smaller could a file be? Following the payload of a matrix as ideas are added (Fig.~\ref{fig:floor}a), storing the
steps between entries and compressing them with the strongest general-purpose compressor shrinks the file a lot, but
modeling the counts, as \sone{} does, removes nearly a third of what is left. The best of four count models we
evaluated (Poisson, negative binomial, and two models conditioned on sequencing depth and on cell clusters), fitted on
half of each matrix's cells, scored on the other half and charged nothing for its own parameters, was a median of
\nm{redund-s1}\% shorter than the whole \sone{} file (range \nm{redund-s1-lo}\% to \nm{redund-s1-hi}\%; Supplementary
Section~S1.5, Table~S10 and Fig.~S2). This is a reference, not a lower bound:
models of the dependence between genes or between neighboring cells, or latent-variable models such as
scVI~\cite{lopez2018deep}, could lower it, and we did not test them. Under the models we tested, most of the remaining bits
in UMI data record which molecules happened to be captured, a random sample given each cell's expression rates that a
lossless format must store, although the rates themselves are only estimated. Nor is anything left for a byte-level
compressor, since zstd-19 does not shrink an \sone{} bitstream at all (Supplementary Table~S13).

How fast could a code this small be decoded? On one core the integer codes trade size for speed along a clear frontier
(Fig.~\ref{fig:floor}b): byte- and bit-aligned codes decode almost as fast as a core can write the output but store three
to twelve times more bits, and entropy coders reach small sizes at a fraction of that speed. No code we measured was both
as small as \sone{} and faster. Extrapolated to \sone's size, the trend of the other codes predicts the rate a code that
small could be expected to reach, and \sone{} decodes at \nm{trend-s1-pct}\% of it (95\% interval
\nm{trend-s1-lo}--\nm{trend-s1-hi}\%): within the uncertainty, it lies on the trend. The other codes are our own
implementations, vectorized with AVX2 where the code allows, except zstd, which is the library, and the order-0 rANS
coder is scalar; the trend is therefore indicative, and faster implementations of these codes would raise it.

What matters in practice is the delivered rate (Eq.~\ref{eq:reff}), and relative to the ideal code it depends on how much
bandwidth each decoding core must serve (Fig.~\ref{fig:floor}c). When cores are plentiful relative to the link, as when a
32-core machine reads from a 1\,Gbit/s connection, \sone{} delivers \nm{frac-s1-32c}\% of what the ideal code would, more
than any other code. Above about \nm{frac-cross-gbit}\,Gbit/s per core, zstd's larger but faster stream delivers more.
Decoding speed, not size, is where the remaining headroom lies.

\subsection{What \sone{} costs to write}

Writing is the price of a small file (Fig.~\ref{fig:floor}d). Across \nm{figlim-write-n} matrices of
\nm{figlim-write-cells-lo} to \nm{figlim-write-cells-hi} cells, writing \sone{} took a median of \nm{figlim-write-s1-t}
times as long as writing uncompressed CSC arrays and \nm{figlim-write-s1-m} times as much memory beyond the input, and
neither ratio grew with the size of the matrix (Supplementary Table~S9). That is faster than gzip-compressed AnnData (\nm{figlim-write-gz-t} times
CSC) or TileDB-SOMA and about as fast as the 10x HDF5 file, but slower than formats that store raw or lightly compressed
arrays, with about three times the memory of AnnData's writer. The writer encodes a whole matrix in memory; an atlas
is written one sample at a time, so its memory follows the largest sample, not the atlas. A matrix is written once and
read many times.

\subsection{\sone{} is integrated with the single-cell software ecosystem}

\begin{figure*}[tbp]
\centering
\resizebox{\linewidth}{!}{%
\begin{tikzpicture}[
  font=\sffamily\scriptsize,
  src/.style={draw=gen!80!black, fill=gen!10, rounded corners=1.5pt, minimum width=2.9cm, minimum height=0.62cm, align=center},
  hub/.style={draw=sone!80!black, fill=sone!12, rounded corners=2pt, align=center, inner sep=4pt},
  out/.style={draw=#1!80!black, fill=#1!10, rounded corners=1.5pt, minimum width=3.3cm, minimum height=0.62cm, align=center},
  code/.style={draw=ink2!40, fill=ink2!5, rounded corners=1pt, align=left, inner sep=3pt, font=\ttfamily\tiny, anchor=west},
  arr/.style={-{Stealth[length=4pt]}, thick, ink2},
  hdr/.style={font=\sffamily\small\bfseries, text=ink2},
]
\node[hdr] at (0,0.75) {Your data};
\node[hdr] at (6.3,0.75) {\sone{} files};
\node[hdr] at (11.8,0.75) {Single-cell software ecosystem};

\node[src] (cr) at (0,0)     {Cell Ranger HDF5 / MTX};
\node[src] (ss) at (0,-0.85) {STARsolo output};
\node[src] (ad) at (0,-1.7)  {AnnData (.h5ad, Zarr)};
\node[src] (sr) at (0,-2.55) {SCE / Seurat (R)};
\node[src] (sp) at (0,-3.4)  {spatial count matrices};

\node[hub, minimum width=2.6cm] (wr) at (2.95,-1.7) {\textbf{singlet writer}\\lossless, verified\\on write};
\foreach \s in {cr,ss,ad,sr,sp} \draw[arr] (\s.east) -- (wr.west);

\node[hub, minimum width=2.9cm, minimum height=2.3cm] (obj) at (6.3,-1.7) {};
\node[font=\sffamily\scriptsize\bfseries, text=sone!80!black] at (6.3,-0.82) {disk or object store};
\node[draw=sone, fill=white, minimum width=2.4cm, font=\sffamily\tiny] at (6.3,-1.2) {dataset manifest (.json)};
\node[draw=sone, fill=sone!30, minimum width=2.4cm, font=\sffamily\tiny] at (6.3,-1.6) {sample objects (.s1)};
\node[draw=gen, fill=gen!15, minimum width=2.4cm, font=\sffamily\tiny] at (6.3,-2.0) {packs: genes, barcodes};
\node[font=\sffamily\tiny, text=ink2] at (6.3,-2.5) {HTTP range reads};
\draw[arr] (wr.east) -- (obj.west);

\node[out=sone] (py)  at (10.8,0.0)  {\textbf{AnnData} (Python)};
\node[out=sone] (pt)  at (10.8,-1.0) {\textbf{PyTorch} sparse minibatches};
\node[out=sone]   (sce) at (10.8,-2.0) {\textbf{SingleCellExperiment} (R)};
\node[out=sone]   (seu) at (10.8,-3.0) {\textbf{Seurat} (R)};
\node[out=sone]  (cpp) at (10.8,-4.0) {\textbf{C++} CSC arrays};
\foreach \o in {py,pt,sce,seu,cpp} \draw[arr] (obj.east) -- (\o.west);

\node[code] at (12.6,0.0)  {import singlet\\adata = singlet.load("pbmc10k.s1")};
\node[code] at (12.6,-1.0) {from singlet.torch import S1Cells\\ds = S1Cells("https://.../pbmc10k.s1", batch\_size=512)\\for b in DataLoader(ds, batch\_size=None): b["X"]};
\node[code] at (12.6,-2.0) {sce <- singlet::load("pbmc10k.s1", as = "sce")};
\node[code] at (12.6,-3.0) {so \ <- singlet::load("pbmc10k.s1", as = "seurat")};
\node[code] at (12.6,-4.0) {// header-only C++ library:\\// decode cells c0..c1 into CSC arrays};

\node[code] at (-1.45,-4.6) {singlet.write\_s1(adata, "sample.s1")\ \ \ \ \ \ \ \ \# Python\\singlet::write\_s1(sce, "sample.s1")\ \ \ \ \ \ \ \ \ \# R};
\end{tikzpicture}}
\caption{\textbf{\sone{} in the single-cell ecosystem.} Count matrices from Cell Ranger, STARsolo, AnnData,
SingleCellExperiment, Seurat or spatial pipelines are written once as \sone{} files, and the writer checks that the file
decodes to exactly the input. The \texttt{singlet} package reads them into AnnData, PyTorch minibatches,
SingleCellExperiment, Seurat or plain C++ arrays, from a local file or by HTTP range requests. The code beside each
target is the complete call (\texttt{DataLoader} is PyTorch's); Table~S14 gives the time each takes on two
benchmark datasets. All calls are in \texttt{singlet}~\nm{rel-singlet_py} (Python) and \nm{rel-singlet_r} (R).}
\label{fig:eco}
\end{figure*}
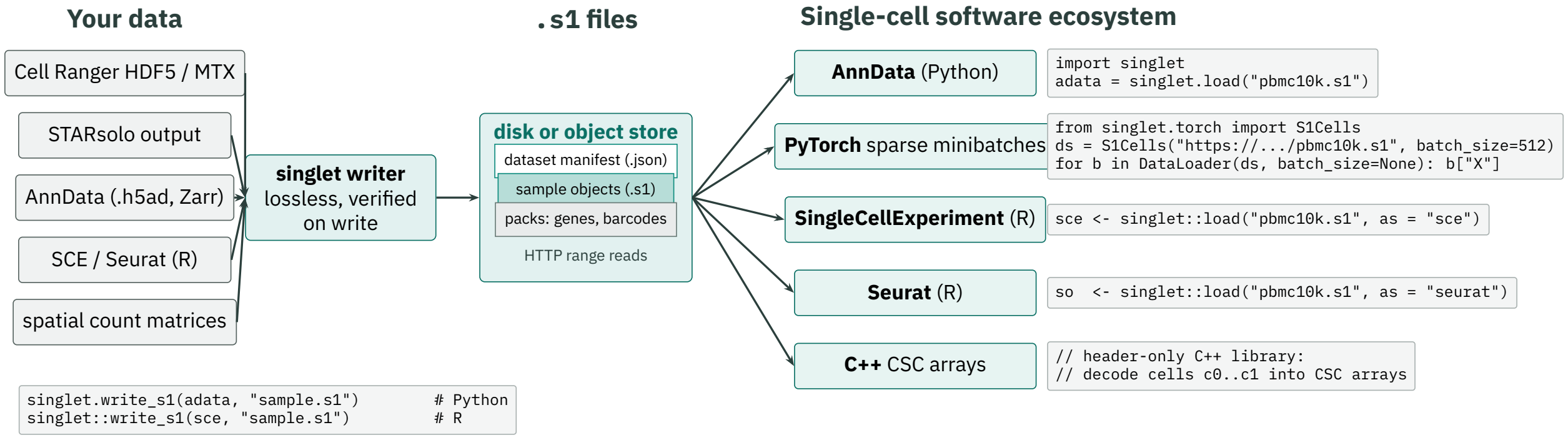

\sone{} is designed for easy use within the single-cell software ecosystem through the open-source \texttt{singlet}
package for Python and R (Fig.~\ref{fig:eco}). One call stores a matrix from AnnData, SciPy, SingleCellExperiment or Seurat, after
checking that the file decodes to exactly the input; one call loads it back as any of these, with the original counts,
gene identifiers and barcodes, faster than reading the equivalent AnnData or 10x file (Supplementary
Table~S14). Every reader takes a local path or a URL and fetches only the blocks it needs, so the same code
reads a file on a laptop, a cluster or a cloud bucket. For machine learning, \texttt{singlet.torch} streams decoded
minibatches with nothing downloaded or converted first: \texttt{S1Cells} reads one file, and \texttt{AtlasCells} streams the
cells that match a metadata filter from the many samples of an atlas, mapping them onto one gene axis and dividing samples
between DataLoader workers and distributed ranks. A header-only C++ library decodes any range of cells into CSC arrays.
After \texttt{pip install singlet}, the calls in Fig.~\ref{fig:eco} are all it takes to convert a dataset and train on it.

\section{Discussion}
\label{sec:discussion}

What changes when a format knows what it stores? Generic arrays and byte compressors serve well while a matrix lives on
the disk next to the analysis that uses it, and they remain the natural choice for computing on data in place. An archive
of billions of cells, read across networks by models that see every cell many times, rewards a different trade-off. \sone{} instead describes the counts with what is known about
them, and the result sits close to every limit we could measure: within a few percent of the best count models we were able to discover
in size, on the trend of existing codes in decoding speed, and at the speed of a 1\,Gbit/s link on four cores.

In cloud storage, the bits per cell, the round trips per minibatch and the fees per request and per byte set both the speed
and the cost of every epoch. A format that is small, fast to decode and readable in part moves the bottleneck from storage
back to the model: a training loader started from a remote \sone{} file in under a second and kept the link busy without
downloading or converting anything first. Size is also money: at Amazon S3 Standard list prices, a billion cells, at the median size per cell
of our matrices, would take \nm{bn-s1-tb}\,TB as \sone{} against \nm{bn-gz-tb}\,TB as gzip-compressed AnnData, costing
\$\nm{bn-s1-store} against \$\nm{bn-gz-store} a year to store and \$\nm{bn-s1-egress} against \$\nm{bn-gz-egress} in
transfer fees for every copy downloaded to the internet. The same latency matters even more to an AI agent working in a loop: an
agent that pulls the cells of one study, analyzes them and decides what to fetch next waits on storage at every step, and a
second per fetch instead of a minute per download is the difference between iterating within one response and not
iterating at all. Because each sample file is named by a hash of its contents, a link or a citation identifies exactly the
bytes that were analyzed, so an agent's analysis can be checked and repeated.

Does faster loading make training faster? That depends on how much computation each cell costs, which we estimated from
published architectures (Supplementary Table~S12). Training on one cell costs about
\nm{comp-geneformer-gflop}\,GFLOP for Geneformer~\cite{theodoris2023transfer} and \nm{comp-scgpt-gflop}\,GFLOP for
scGPT~\cite{cui2024scgpt}, but only \nm{comp-ae-gflop}\,GFLOP for a dense autoencoder over 20,000 genes and
\nm{comp-scvi-gflop}\,GFLOP for scVI or scANVI~\cite{lopez2018deep,xu2021scanvi} at their default sizes. At
\nm{comp-util}\% of an H100's peak~\cite{nvidia2022h100}, near the best utilization reported for training large
transformers~\cite{chowdhery2023palm}, one GPU trains these transformers on \nm{comp-scgpt-cps} to
\nm{comp-geneformer-cps} cells per second, and one 1\,Gbit/s link feeds \nm{comp-geneformer-gpus-s1} to
\nm{comp-scgpt-gpus-s1} such GPUs with \sone{} but \nm{comp-geneformer-gpus-gz} to \nm{comp-scgpt-gpus-gz} with
gzip-compressed AnnData. On a single GPU they are compute-bound with any format, and storage becomes the bottleneck when
tens of GPUs share a link, \nm{bn-ratio} times sooner without \sone. Smaller models are the opposite: one GPU could train
scVI on \nm{comp-scvi-mcps} million cells per second and the autoencoder on \nm{comp-ae-mcps} million, which takes
\nm{comp-scvi-gbit-s1} to \nm{comp-ae-gbit-s1}\,Gbit/s as \sone{} and \nm{comp-scvi-gbit-gz} to
\nm{comp-ae-gbit-gz}\,Gbit/s as gzip-compressed AnnData, more than most storage links deliver. Such models wait on their
data, and a format \nm{bn-ratio} times smaller lets them train up to \nm{bn-ratio} times faster from the same link, given
\nm{comp-scvi-cores} to \nm{comp-ae-cores} cores to decode it. These are estimates from model sizes, not measured training
runs.

\begin{table}[tbp]
\centering
\caption{Where \sone{} helps, and where another container serves better}
\label{tab:when}
\footnotesize
\begin{tabularx}{\linewidth}{@{}>{\raggedright}p{3.35cm} >{\raggedright\arraybackslash}X@{}}
\toprule
Use & Suited format \\
\midrule
Archiving, sharing & \sone: smallest, named by content \\
Training from remote storage & \sone: partial reads, few requests \\
An agent fetching cells & \sone: first cells within a second \\
Analysis in memory & any: \sone{} loads into AnnData, SciPy, Seurat \\
Repeated reads from memory & uncompressed CSC or h5ad \\
In-place, memory-mapped compute & uncompressed HDF5 or Zarr \\
One gene across all cells & gene-indexed (TileDB-SOMA) \\
Edits, appended cells & AnnData, Zarr, TileDB-SOMA (\sone{} is immutable) \\
Annotations, embeddings, layers & AnnData or MuData, beside \sone{} \\
\bottomrule
\end{tabularx}
\end{table}

\sone{} is a format for storing and moving counts, and Table~\ref{tab:when} sums up where it helps and where an
established container serves better.

\para{Costs and limitations}\sone's decoder spends more time per entry than byte- or bit-aligned codes, so it keeps up with
a link only when there are enough cores for it: above about \nm{frac-cross-gbit}\,Gbit/s per decoding core, a larger but
faster code delivers more, and going faster at the same size would take a new kind of decoder, not a smaller file. Its
writer is slower than those of uncompressed formats and needs several times their memory. It stores whole-number counts
only, not the annotations of an AnnData object, so it complements rather than replaces such containers. And it is a format
for storing and moving counts, not for computing on them in place: unlike uncompressed HDF5 or Zarr arrays, its entries
cannot be memory-mapped and traversed without decoding. Because blocks decode independently and quickly, an out-of-core
analysis can instead stream a matrix block by block, holding only the cells it is working on.

Our timings come from one type of cluster node (\nm{cpu}, AVX2) reading a spinning disk. Processors without AVX2, such as
ARM processors, run the portable decoder at about a third of the rate, and on faster disks uncompressed arrays would gain
as they do from the page cache. The network experiments used one emulated object store and one real one, read from one
place; object stores also limit request rates and charge per request, which favors formats that fetch a minibatch in few
requests (Supplementary Section~S2). Each matrix stores its own gene permutation and gene identifiers, so
matrices built on different genome annotations are aligned by identifier when read together. \sone{} keeps the counts
exactly but not their analysis context: annotations, embeddings and processing history belong to AnnData, MuData or an
atlas's metadata tables, joined to the counts by sample and barcode. Finally, integrity has three levels. A downloaded
object is checked against its name, a hash of all its bytes; every read checks the header's CRC and the entropy coder's
end states in each block it decodes; and a hash of the decoded matrix confirms on request that two files hold the same
data. A reader of a few blocks cannot check the object's hash, and version~1 of the format has no per-block checksum, so
a corrupted raw bit or row key in a fetched block can pass unnoticed (Supplementary File~2). Publishing a digest of every
block in the dataset manifest would let partial readers verify each block they fetch without changing the sample files.

\para{Conclusion}\label{sec:conclusion}Count matrices are the one object that every single-cell analysis, and every model
trained on single-cell data, reads. \sone{} stores them close to the best count models we could fit, decodes them about as fast as codes of
their size allow, reads them in part from anywhere, and returns exactly the original counts to
Python, R and C++. We propose it as a standard encoding for count matrices in archives, atlases and training pipelines,
and \texttt{pip install singlet} is all it takes to try it. The same structure, many small counts with heavy-tailed
frequencies, appears beyond single cells: bulk RNA-seq counts and a text corpus stored as word counts were also less than
half the size of compressed AnnData as \sone{} files (Supplementary Section~S1.6).

\section{Methods}
\label{sec:setup}\label{sec:mmethods}

Every number, table and figure in this paper is produced by one pipeline from public data
(\texttt{papers/manuscripts/s1-format/bench} in the \texttt{singlet} repository); the Supplementary Methods
(Section~S3) give the full protocol, Supplementary Section~S1 the detailed results, and
Supplementary File~2 the format specification.

\para{Data}\nm{nMatrices} count matrices from \nm{nDatasets} public datasets in \nm{nProtocolClasses} protocol classes
(droplet, plate-based, combinatorial, multimodal and spatial data, from a thousand to more than a million cells;
Supplementary Table~S2) were downloaded from their primary repositories, checked against recorded
SHA-256 digests and converted to one canonical sparse matrix with the source's gene identifiers and barcodes. Matrices with
non-integer values were rejected rather than rounded.

\para{Formats}Each format was written from the canonical matrix by its own library with default or recommended settings
(Supplementary Table~S1), read back and compared with the canonical matrix. File size includes gene
identifiers and barcodes.

\para{Read speed}Each read ran in a fresh process pinned to \nm{threadsHeadline} cores of a cluster node (\nm{cpu}), after
the library had been loaded and used once, untimed; files were evicted from the operating system's cache before each of
three timed repeats, and we report medians. The core sweep read the same files on 1 to 44 cores of an otherwise idle
48-core node.

\para{Training loaders}Loaders read minibatches of 512 cells, each made of eight blocks of 64 consecutive cells at random
offsets, into PyTorch sparse tensors, from a local S3-compatible object store whose bandwidth (0.1 to 10\,Gbit/s) and added
latency (0 to 200\,ms) we controlled, and from Cloudflare R2 over the public internet. We recorded the time from a new
process to the first minibatch and the time of each later one, for three seeds. Costs per epoch use the bytes and requests
counted at the emulated store and providers' published prices.

\para{Size floor}Poisson, negative binomial and nonparametric count models conditioned on cell depth, and on cell cluster,
were fitted on half of each matrix's cells and scored on the other half, zeros
included~\cite{hafemeister2019normalization,townes2019feature}. The shortest code length among them, charged nothing for
the models' own parameters, is our reference for the floor; it is a reference, not a bound.

\para{Speed frontier}A C++ benchmark (Supplementary Section~S3.5) encoded each matrix's row-index steps and values with raw 32-bit arrays, fixed-width
bytes, LEB128 varints, Stream VByte~\cite{lemire2018stream}, SIMD bit-packing~\cite{lemire2015decoding}, an order-0 rANS
coder~\cite{duda2013asymmetric}, and zstd at levels 3 and 19, and decoded each, and the \sone{} member, on one pinned core
(AVX2), checked against the input. Only writing the output arrays gives the rate no decoder can exceed by much; the
\emph{ideal code} stores the floor's code length and decodes at that rate. The trend is a power law, fitted to the other
codes' time per entry against their size on each matrix's frontier and evaluated at \sone's size, with an interval from
1,000 bootstrap resamples of the matrices.

\para{Write cost}Each format was written from the canonical matrix in memory, in a fresh process, recording wall time and
peak resident memory beyond the loaded input, each relative to writing uncompressed CSC arrays of the same matrix.

\section*{Data and code availability}
All datasets are public; accessions, file names, licenses and SHA-256 checksums are in \texttt{datasets.yaml} and
Supplementary Table~S2. The \sone{} codec, its Python, R and C++ interfaces (\texttt{singlet}
\nm{rel-singlet_py} for Python and \nm{rel-singlet_r} for R, \url{https://github.com/Singlet-Bio/singlet}), and the
benchmark pipeline that produces every figure, table and number in this paper
(\texttt{papers/manuscripts/s1-format/bench}) are open source under the MIT license, with the per-stage results behind the
figures in \texttt{papers/manuscripts/s1-format/results}. The version used for this preprint is tagged
\texttt{s1-paper-biorxiv}: \url{https://github.com/Singlet-Bio/singlet/tree/s1-paper-biorxiv/papers/manuscripts/s1-format}.
The supplementary material (Supplementary File~1) and the format
specification (Supplementary File~2) follow the references.

\section*{Acknowledgments}
Computations ran on the Clipper cluster at Grand Valley State University; the author thanks the GVSU HPC team for their
support. This work used Anvil at Purdue University through allocation BIO260157 from the Advanced Cyberinfrastructure
Coordination Ecosystem: Services \& Support (ACCESS) program, which is supported by U.S. National Science Foundation
grants \#2138259, \#2138286, \#2138307, \#2137603 and \#2138296. \emph{AI use:} Claude (Anthropic; Claude 5.5-generation models) discovered the codec against benchmarks the author
designed, wrote all code and figures, and drafted the manuscript and its supplements. The author designed the experiments
and evaluation, revised the text, verified all results, and is responsible for the content.

\bibliographystyle{IEEEtran}
\bibliography{refs}

\begin{thebibliography}{10}
\providecommand{\url}[1]{#1}
\csname url@samestyle\endcsname
\providecommand{\newblock}{\relax}
\providecommand{\bibinfo}[2]{#2}
\providecommand{\BIBentrySTDinterwordspacing}{\spaceskip=0pt\relax}
\providecommand{\BIBentryALTinterwordstretchfactor}{4}
\providecommand{\BIBentryALTinterwordspacing}{\spaceskip=\fontdimen2\font plus
\BIBentryALTinterwordstretchfactor\fontdimen3\font minus \fontdimen4\font\relax}
\providecommand{\BIBforeignlanguage}[2]{{%
\expandafter\ifx\csname l@#1\endcsname\relax
\typeout{** WARNING: IEEEtran.bst: No hyphenation pattern has been}%
\typeout{** loaded for the language `#1'. Using the pattern for}%
\typeout{** the default language instead.}%
\else
\language=\csname l@#1\endcsname
\fi
#2}}
\providecommand{\BIBdecl}{\relax}
\BIBdecl

\bibitem{barrett2013geo}
T.~Barrett, S.~E. Wilhite, P.~Ledoux, C.~Evangelista, I.~F. Kim, M.~Tomashevsky, K.~A. Marshall, K.~H. Phillippy, P.~M. Sherman, M.~Holko, A.~Yefanov, H.~Lee, N.~Zhang, C.~L. Robertson, N.~Serova, S.~Davis, and A.~Soboleva, ``{NCBI GEO}: archive for functional genomics data sets---update,'' \emph{Nucleic Acids Research}, vol.~41, no.~D1, pp. D991--D995, 2013.

\bibitem{seqout}
``seqout.org: an index of public sequencing studies,'' \url{https://seqout.org}, 2026, sample and cell counts curated from GEO, SRA, ENA and other archives; accessed November 2026.

\bibitem{svensson2018exponential}
V.~Svensson, R.~Vento-Tormo, and S.~A. Teichmann, ``Exponential scaling of single-cell {RNA-seq} in the past decade,'' \emph{Nature Protocols}, vol.~13, pp. 599--604, 2018.

\bibitem{sikkema2023integrated}
L.~Sikkema, C.~Ram{\'i}rez-Su{\'a}stegui, D.~C. Strobl, others, and F.~J. Theis, ``An integrated cell atlas of the lung in health and disease,'' \emph{Nature Medicine}, vol.~29, pp. 1563--1577, 2023.

\bibitem{czi2025cellxgene}
{CZI Cell Science Program}, S.~Abdulla \emph{et~al.}, ``{CZ CELL$\times$GENE Discover}: a single-cell data platform for scalable exploration, analysis and modeling of aggregated data,'' \emph{Nucleic Acids Research}, vol.~53, no.~D1, pp. D886--D900, 2025.

\bibitem{zhang2025tahoe}
J.~Zhang, A.~A. Ubas, R.~de~Borja, V.~Svensson, others, H.~Goodarzi, and J.~Yu, ``{Tahoe-100M}: A giga-scale single-cell perturbation atlas for context-dependent gene function and cellular modeling,'' \emph{bioRxiv}, 2025.

\bibitem{lopez2018deep}
R.~Lopez, J.~Regier, M.~B. Cole, M.~I. Jordan, and N.~Yosef, ``Deep generative modeling for single-cell transcriptomics,'' \emph{Nature Methods}, vol.~15, pp. 1053--1058, 2018.

\bibitem{theodoris2023transfer}
C.~V. Theodoris, L.~Xiao, A.~Chopra, others, and P.~T. Ellinor, ``Transfer learning enables predictions in network biology,'' \emph{Nature}, vol. 618, pp. 616--624, 2023.

\bibitem{cui2024scgpt}
H.~Cui, C.~Wang, H.~Maan, others, and B.~Wang, ``{scGPT}: toward building a foundation model for single-cell multi-omics using generative {AI},'' \emph{Nature Methods}, vol.~21, pp. 1470--1480, 2024.

\bibitem{virshup2024anndata}
I.~Virshup, S.~Rybakov, F.~J. Theis, P.~Angerer, and F.~A. Wolf, ``anndata: Access and store annotated data matrices,'' \emph{Journal of Open Source Software}, vol.~9, no. 101, p. 4371, 2024.

\bibitem{tiledbsoma}
{TileDB, Inc.} and {Chan Zuckerberg Initiative}, ``{TileDB-SOMA},'' Software, \url{https://github.com/single-cell-data/TileDB-SOMA}, 2025, version as run; see Table~1.

\bibitem{bonfield2022cram}
J.~K. Bonfield, ``{CRAM} 3.1: advances in the {CRAM} file format,'' \emph{Bioinformatics}, vol.~38, no.~6, pp. 1497--1503, 2022.

\bibitem{bates2024matrix}
D.~Bates, M.~Maechler, and M.~Jagan, ``{Matrix}: Sparse and dense matrix classes and methods,'' R package, \url{https://CRAN.R-project.org/package=Matrix}, 2024, r package version as run.

\bibitem{virtanen2020scipy}
P.~Virtanen, R.~Gommers, T.~E. Oliphant, M.~Haberland, T.~Reddy, D.~Cournapeau \emph{et~al.}, ``{SciPy} 1.0: fundamental algorithms for scientific computing in {Python},'' \emph{Nature Methods}, vol.~17, no.~3, pp. 261--272, 2020.

\bibitem{boisvert1997matrix}
R.~F. Boisvert, R.~Pozo, K.~Remington, R.~F. Barrett, and J.~J. Dongarra, ``Matrix market: a web resource for test matrix collections,'' in \emph{Quality of Numerical Software}.\hskip 1em plus 0.5em minus 0.4em\relax Springer, 1997, pp. 125--137.

\bibitem{zheng2017massively}
G.~X.~Y. Zheng, J.~M. Terry, P.~Belgrader, others, and J.~H. Bielas, ``Massively parallel digital transcriptional profiling of single cells,'' \emph{Nature Communications}, vol.~8, p. 14049, 2017.

\bibitem{tenx_h5}
{10x Genomics}, ``Feature barcode matrices ({HDF5} format), {Cell Ranger} documentation,'' \url{https://www.10xgenomics.com/support/software/cell-ranger/latest/analysis/outputs/cr-outputs-h5-matrices}, 2025.

\bibitem{loompy}
{Linnarsson Lab}, ``loompy: working with {Loom} files,'' Software and file-format documentation, \url{https://linnarssonlab.org/loompy/}, 2025.

\bibitem{hdf5}
{The HDF Group}, ``Hierarchical data format, version 5,'' Software, \url{https://github.com/HDFGroup/hdf5}, 2025.

\bibitem{zarr}
A.~Miles, J.~Kirkham, M.~Durant, J.~Bourbeau, T.~Onalan, J.~Hamman, Z.~Patel \emph{et~al.}, ``zarr-developers/zarr-python,'' Software, Zenodo, 2025.

\bibitem{deutsch1996deflate}
L.~P. Deutsch, ``{DEFLATE} compressed data format specification version 1.3,'' RFC 1951, 1996.

\bibitem{collet2021zstd}
Y.~Collet and M.~Kucherawy, ``Zstandard compression and the 'application/zstd' media type,'' RFC 8878, 2021.

\bibitem{papadopoulos2016tiledb}
S.~Papadopoulos, K.~Datta, S.~Madden, and T.~Mattson, ``The {TileDB} array data storage manager,'' \emph{Proceedings of the VLDB Endowment}, vol.~10, no.~4, pp. 349--360, 2016.

\bibitem{parks2025bpcells}
B.~Parks and W.~J. Greenleaf, ``Scalable high-performance single cell data analysis with {BPCells},'' \emph{bioRxiv}, 2025.

\bibitem{parquet}
{The Apache Software Foundation}, ``Apache {Parquet} file format,'' \url{https://parquet.apache.org/docs/file-format/}, 2025.

\bibitem{tahoe100m_hf}
{Tahoe Therapeutics}, ``{Tahoe-100M} dataset (parquet release),'' Hugging Face, \url{https://huggingface.co/datasets/tahoebio/Tahoe-100M}, 2025, one row per cell with list columns \texttt{genes} and \texttt{expressions}.

\bibitem{ruiter2024vcsc}
S.~Ruiter, S.~Wolfgang, M.~Tunnell, T.~Triche, Jr., E.~Carrier, and Z.~DeBruine, ``Value-compressed sparse column ({VCSC}): Sparse matrix storage for redundant data,'' in \emph{2024 Data Compression Conference (DCC)}.\hskip 1em plus 0.5em minus 0.4em\relax IEEE, 2024.

\bibitem{wolfgang2024vcsc}
S.~Wolfgang, S.~Ruiter, M.~Tunnell, T.~Triche, Jr., E.~Carrier, and Z.~DeBruine, ``Value-compressed sparse column ({VCSC}): Sparse matrix storage for single-cell omics data,'' in \emph{2024 IEEE International Conference on Big Data (BigData)}.\hskip 1em plus 0.5em minus 0.4em\relax IEEE, 2024.

\bibitem{lemire2018stream}
D.~Lemire, N.~Kurz, and C.~Rupp, ``Stream {VByte}: Faster byte-oriented integer compression,'' \emph{Information Processing Letters}, vol. 130, pp. 1--6, 2018.

\bibitem{lemire2015decoding}
D.~Lemire and L.~Boytsov, ``Decoding billions of integers per second through vectorization,'' \emph{Software: Practice and Experience}, vol.~45, no.~1, pp. 1--29, 2015.

\bibitem{cover2006elements}
T.~M. Cover and J.~A. Thomas, \emph{Elements of Information Theory}, 2nd~ed.\hskip 1em plus 0.5em minus 0.4em\relax Wiley, 2006.

\bibitem{duda2013asymmetric}
\BIBentryALTinterwordspacing
J.~Duda, ``Asymmetric numeral systems: entropy coding combining speed of {Huffman} coding with compression rate of arithmetic coding,'' \emph{arXiv preprint arXiv:1311.2540}, 2013. [Online]. Available: \url{https://arxiv.org/abs/1311.2540}
\BIBentrySTDinterwordspacing

\bibitem{giesen2014interleaved}
\BIBentryALTinterwordspacing
F.~Giesen, ``Interleaved entropy coders,'' \emph{arXiv preprint arXiv:1402.3392}, 2014. [Online]. Available: \url{https://arxiv.org/abs/1402.3392}
\BIBentrySTDinterwordspacing

\bibitem{moffat2017ans}
A.~Moffat and M.~Petri, ``{ANS}-based index compression,'' in \emph{Proceedings of the 2017 ACM on Conference on Information and Knowledge Management (CIKM)}.\hskip 1em plus 0.5em minus 0.4em\relax ACM, 2017, pp. 677--686.

\bibitem{moffat2020large}
------, ``Large-alphabet semi-static entropy coding via asymmetric numeral systems,'' \emph{ACM Transactions on Information Systems}, vol.~38, no.~4, pp. 1--33, 2020.

\bibitem{pibiri2021techniques}
G.~E. Pibiri and R.~Venturini, ``Techniques for inverted index compression,'' \emph{ACM Computing Surveys}, vol.~53, no.~6, pp. 1--36, 2021.

\bibitem{numanagic2016comparison}
I.~Numanagi{\'c}, J.~K. Bonfield, F.~Hach, others, and S.~C. Sahinalp, ``Comparison of high-throughput sequencing data compression tools,'' \emph{Nature Methods}, vol.~13, pp. 1005--1008, 2016.

\bibitem{hernaez2019genomic}
M.~Hernaez, D.~Pavlichin, T.~Weissman, and I.~Ochoa, ``Genomic data compression,'' \emph{Annual Review of Biomedical Data Science}, vol.~2, pp. 19--37, 2019.

\bibitem{danek2018gtc}
A.~Danek and S.~Deorowicz, ``{GTC}: how to maintain huge genotype collections in a compressed form,'' \emph{Bioinformatics}, vol.~34, no.~11, pp. 1834--1840, 2018.

\bibitem{lan2021genozip}
D.~Lan, R.~Tobler, Y.~Souilmi, and B.~Llamas, ``Genozip: a universal extensible genomic data compressor,'' \emph{Bioinformatics}, vol.~37, no.~16, pp. 2225--2230, 2021.

\bibitem{townes2019feature}
F.~W. Townes, S.~C. Hicks, M.~J. Aryee, and R.~A. Irizarry, ``Feature selection and dimension reduction for single-cell {RNA-Seq} based on a multinomial model,'' \emph{Genome Biology}, vol.~20, p. 295, 2019.

\bibitem{kim2020demystifying}
T.~H. Kim, X.~Zhou, and M.~Chen, ``Demystifying ``drop-outs'' in single-cell {UMI} data,'' \emph{Genome Biology}, vol.~21, p. 196, 2020.

\bibitem{svensson2020droplet}
V.~Svensson, ``Droplet {scRNA-seq} is not zero-inflated,'' \emph{Nature Biotechnology}, vol.~38, pp. 147--150, 2020.

\bibitem{hafemeister2019normalization}
C.~Hafemeister and R.~Satija, ``Normalization and variance stabilization of single-cell {RNA-seq} data using regularized negative binomial regression,'' \emph{Genome Biology}, vol.~20, p. 296, 2019.

\bibitem{furusawa2003zipf}
C.~Furusawa and K.~Kaneko, ``Zipf's law in gene expression,'' \emph{Physical Review Letters}, vol.~90, no.~8, p. 088102, 2003.

\bibitem{dascenzo2025scdataset}
\BIBentryALTinterwordspacing
D.~D'Ascenzo and S.~Cultrera~di Montesano, ``{scDataset}: Scalable data loading for deep learning on large-scale single-cell omics,'' in \emph{Proceedings of the 43rd International Conference on Machine Learning}, ser. Proceedings of Machine Learning Research, vol. 306.\hskip 1em plus 0.5em minus 0.4em\relax PMLR, 2026, pp. 22\,246--22\,262. [Online]. Available: \url{https://proceedings.mlr.press/v306/d-ascenzo26a.html}
\BIBentrySTDinterwordspacing

\bibitem{tiledbsomaml}
{TileDB, Inc.} and {Chan Zuckerberg Initiative}, ``{TileDB-SOMA-ML}: machine-learning tools for {TileDB-SOMA},'' Software, \url{https://github.com/single-cell-data/TileDB-SOMA-ML}, 2025, package \texttt{tiledbsoma-ml}; version as run.

\bibitem{abernathey2021cloud}
R.~P. Abernathey, T.~Augspurger, A.~Banihirwe, C.~C. Blackmon-Luca, T.~J. Crone, C.~L. Gentemann, J.~J. Hamman, N.~Henderson, C.~Lepore, T.~A. McCaie, N.~H. Robinson, and R.~P. Signell, ``Cloud-native repositories for big scientific data,'' \emph{Computing in Science \& Engineering}, vol.~23, no.~2, pp. 26--35, 2021.

\bibitem{durner2023exploiting}
D.~Durner, V.~Leis, and T.~Neumann, ``Exploiting cloud object storage for high-performance analytics,'' \emph{Proceedings of the VLDB Endowment}, vol.~16, no.~11, pp. 2769--2782, 2023.

\bibitem{xu2021scanvi}
C.~Xu, R.~Lopez, E.~Mehlman, J.~Regier, M.~I. Jordan, and N.~Yosef, ``Probabilistic harmonization and annotation of single-cell transcriptomics data with deep generative models,'' \emph{Molecular Systems Biology}, vol.~17, no.~1, p. e9620, 2021.

\bibitem{nvidia2022h100}
{NVIDIA}, ``{NVIDIA H100 Tensor Core GPU} datasheet,'' \url{https://www.nvidia.com/en-us/data-center/h100/}, 2022, dense BF16 989 TFLOP/s and FP32 67 TFLOP/s, SXM form factor.

\bibitem{chowdhery2023palm}
A.~Chowdhery, S.~Narang, J.~Devlin \emph{et~al.}, ``{PaLM}: Scaling language modeling with pathways,'' \emph{Journal of Machine Learning Research}, vol.~24, no. 240, pp. 1--113, 2023.

\end{thebibliography}


\section*{Supplementary material}

**Table S9:** Writing from the matrix in memory: seconds and peak memory beyond the matrix, one run each.

| Format | HLCA core s | memory GB | TM FACS s | memory GB | PBMC 10k s | memory GB |
|---|---|---|---|---|---|---|
| rds (xz) | 5,932.9 | 8.63 | 1,153.8 | 1.23 | 121.9 | 0.35 |
| CSC + zstd-19 | 1,570.2 | 12.73 | 207.4 | 1.83 | 44.9 | 0.56 |
| TileDB-SOMA | 914.9 | 16.74 | 133.4 | 9.09 | 19.3 | 2.64 |
| MTX.gz | 758.0 | 33.94 | 136.2 | 4.28 | 17.1 | 0.74 |
| rds (gzip) | 723.5 | 8.54 | 135.7 | 1.14 | 14.8 | 0.26 |
| loom | – | – | 43.1 | 14.12 | 7.5 | 4.17 |
| BPCells | 35.3 | 8.66 | 7.5 | 1.23 | 4.3 | 0.44 |
| h5ad gzip | 205.1 | 8.88 | 30.4 | 1.36 | 4.1 | 0.47 |
| 10x HDF5 | 136.6 | 8.63 | 18.3 | 1.12 | 2.6 | 0.21 |
| **.s1** | 118.9 | 30.09 | 13.5 | 4.08 | 2.5 | 1.03 |
| .s1, shared gene pack | 124.8 | 30.09 | 13.6 | 4.08 | 2.3 | 1.03 |
| Parquet COO | 58.7 | 4.46 | 6.2 | 0.64 | 1.2 | 0.20 |
| Zarr v3 sharded | 39.8 | 12.96 | 5.2 | 2.11 | 0.9 | 0.50 |
| h5ad lzf | 32.5 | 8.89 | 3.9 | 1.36 | 0.7 | 0.47 |
| AnnData Zarr | 10.1 | 8.88 | 1.2 | 1.35 | 0.3 | 0.46 |
| h5ad (none) | 14.8 | 8.88 | 1.2 | 1.36 | 0.2 | 0.47 |
| CSC, int32 | 10.7 | 4.24 | 1.0 | 0.54 | 0.2 | 0.09 |

**Table S10:** `.s1` payload and cross-validated count-model code lengths, bits per non-zero, median per protocol class.

| Protocol class | $n$ | **.s1** | Poisson | NB | gene $\times$ depth | + cluster |
|---|---|---|---|---|---|---|
| droplet 3’ | 6 | 5.16 | 5.43 | 5.14 | 4.87 | 4.45 |
| droplet nuclei | 1 | 5.21 | 5.82 | 5.07 | 4.91 | 4.55 |
| droplet 5’ | 1 | 4.8 | 5.18 | 4.73 | 4.86 | 4.68 |
| droplet probe | 1 | 4.44 | 4.62 | 4.2 | 4.05 | 3.98 |
| other droplet | 3 | 5.42 | 6.85 | 5.35 | 5.4 | 5.04 |
| combinatorial | 3 | 5.25 | 5.35 | 5.14 | 5.12 | 5.08 |
| plate, UMI | 2 | 5.25 | 6.67 | 5.15 | 5.69 | 5.48 |
| plate, reads | 2 | 10.29 | 337.12 | 10.94 | 12.06 | 12.16 |
| spatial, sequencing | 4 | 5.49 | 5.77 | 5.41 | 5.45 | 5.38 |
| spatial, imaging | 2 | 5.64 | 7.38 | 5.54 | 5.32 | 4.66 |
| multimodal | 4 | 5.06 | 6.59 | 4.87 | 4.84 | 4.63 |


[28] R. R. Stickels, E. Murray, P. Kumar, others, and F. Chen, “Highly sensitive spatial transcriptomics at near-cellular resolution with Slide-seqV2,” *Nature Biotechnology*, vol. 39, pp. 313–319, 2021.

[29] A. Chen, S. Liao, M. Cheng, others, and J. Wang, “Spatiotemporal transcriptomic atlas of mouse organogenesis using DNA nanoball-patterned arrays,” *Cell*, vol. 185, no. 10, pp. 1777–1792.e21, 2022.

[30] M. F. de Oliveira, J. P. Romero, M. Chung, S. R. Williams, others, and S. E. B. Taylor, “High-definition spatial transcriptomic profiling of immune cell populations in colorectal cancer,” *Nature Genetics*, vol. 57, no. 6, pp. 1512–1523, 2025.

[31] A. Janesick, R. Shelansky, A. D. Gottscho, others, and S. E. B. Taylor, “High resolution mapping of the tumor microenvironment using integrated single-cell, spatial and in situ analysis,” *Nature Communications*, vol. 14, p. 8353, 2023.

[32] M. Zhang, X. Pan, W. Jung, others, and X. Zhuang, “Molecularly defined and spatially resolved cell atlas of the whole mouse brain,” *Nature*, vol. 624, pp. 343–354, 2023.

[33] Y. Hao, S. Hao, E. Andersen-Nissen, others, and R. Satija, “Integrated analysis of multimodal single-cell data,” *Cell*, vol. 184, no. 13, pp. 3573–3587.e29, 2021.

**Table S11:** Bits above the count-model reference (the best of four cross-validated count models): whole-file bits per non-zero, bits above the reference, and the share of the file above it, $1 - \text{reference}/\text{bits}$ (median, min, max over matrices). The reference is not a bound, so a share can be negative.

| Format | $n$ | Bits | Above reference | Share (%) | Min | Max |
|---|---|---|---|---|---|---|
| h5ad (none) | 29 | 64.9 | 60.1 | 93 | 81 | 96 |
| CSC, int32 | 29 | 64.3 | 59.6 | 93 | 81 | 94 |
| h5ad lzf | 29 | 39.4 | 34.4 | 87 | 76 | 92 |
| MTX.gz | 29 | 24.9 | 20.4 | 81 | 64 | 85 |
| loom | 16 | 21.9 | 16.5 | 77 | 48 | 85 |
| h5ad gzip | 29 | 18.8 | 13.9 | 74 | 54 | 79 |
| Parquet COO | 29 | 17.7 | 13.2 | 72 | 53 | 81 |
| rds (gzip) | 27 | 18.4 | 13.9 | 71 | 57 | 81 |
| AnnData Zarr | 29 | 14.9 | 10.4 | 69 | 40 | 76 |
| TileDB-SOMA | 29 | 14.8 | 10.5 | 69 | 47 | 75 |
| BPCells | 27 | 16.0 | 10.5 | 69 | 42 | 76 |
| Zarr v3 sharded | 29 | 12.0 | 7.1 | 60 | 28 | 68 |
| 10x HDF5 | 29 | 11.8 | 6.9 | 58 | 28 | 69 |
| CSC + zstd-19 | 29 | 9.7 | 4.8 | 48 | 24 | 55 |
| rds (xz) | 27 | 8.8 | 3.9 | 45 | 15 | 51 |
| **.s1** | 29 | 5.3 | 0.3 | 6 | −8 | 32 |

**Table S12:** Training compute per cell and what feeding one GPU takes (Section S3.8): training FLOPs per cell, cells per second one H100 trains on at 40% of peak, link bandwidth needed at the median bytes per cell of `.s1` and of gzip-compressed AnnData, GPUs one 1 Gbit/s link feeds, and AVX2 cores `.s1` needs to decode for one GPU.

| Model | Prec. | GFLOP | Cells/s | Gbit/s, `.s1` | Gbit/s, gz | GPUs, `.s1` | GPUs, gz | Cores |
|---|---|---|---|---|---|---|---|---|
| Geneformer V1 | BF16 | $1.2 \cdot 10^{2}$ | $3.4 \cdot 10^{3}$ | 0.031 | 0.12 | 33 | 8.5 | 0.066 |
| scGPT | BF16 | $2.4 \cdot 10^{2}$ | $1.6 \cdot 10^{3}$ | 0.015 | 0.056 | 68 | 18 | 0.031 |
| Autoencoder, 20,000 genes | BF16 | $2.5 \cdot 10^{-1}$ | $1.6 \cdot 10^{6}$ | 14 | 55 | 0.07 | 0.018 | 31 |
| scVI / scANVI, 20,000 genes | FP32 | $4.6 \cdot 10^{-2}$ | $5.8 \cdot 10^{5}$ | 5.2 | 20 | 0.19 | 0.05 | 11 |
| scVI / scANVI, 2,000 genes | FP32 | $4.6 \cdot 10^{-3}$ | $5.8 \cdot 10^{6}$ | 52 | 200 | 0.019 | 0.005 | 110 |

**Table S13:** What is left to compress in each code's output (Fig. 4b): bits per non-zero, order-0 and order-1 byte entropy (bits per byte), and the share an order-1 byte coder could remove ($1 - H_1/8$); medians over 22 matrices. Zstd-19 leaves 100.0% of the `.s1` member. The order-0 entropy of the step and value streams is 7.4 bits per non-zero (7.4 as pairs), 1.4 times the floor.

| Code | Bits | $H_0$ | $H_1$ | Removable (%) |
|---|---|---|---|---|
| raw arrays | 64.0 | 3.38 | 2.83 | 65 |
| fixed-width bytes | 32.0 | 5.59 | 3.70 | 54 |
| Stream VByte | 20.0 | 3.94 | 3.22 | 60 |
| LEB128 | 16.2 | 4.19 | 3.86 | 52 |
| SIMD bit-packing | 14.0 | 5.98 | 5.54 | 31 |
| zstd-3 | 8.2 | 8.00 | 7.99 | 0 |
| zstd-19 | 7.5 | 8.00 | 7.98 | 0 |
| order-0 rANS | 7.5 | 8.00 | 7.99 | 0 |
| .s1 | 5.3 | 8.00 | 7.99 | 0 |

**Table S14:** The calls of Fig. 5: seconds from a cold file to the object (median), and whether it holds exactly the source counts.

| Dataset | Language | Call | Seconds | Exact |
|---|---|---|---|---|
| hlca_core | Python | `anndata.read_h5ad` | 36.85 | True |
| hlca_core | Python | `scanpy.read_10x_h5` | 52.81 | True |
| hlca_core | Python | `singlet.load` | 30.64 | True |
| hlca_core | C++ | `pz2::Matrix::open + decode (member in memory)` | 3.13 | – |
| hlca_core | R | `Seurat::Read10X_h5` | 232.31 | True |
| hlca_core | R | `CreateSeuratObject(Read10X_h5)` | 300.37 | True |
| hlca_core | R | `zellkonverter::readH5AD` | 76.54 | True |
| hlca_core | R | `singlet::load(as='sce')` | 31.93 | True |
| hlca_core | R | `singlet::load(as='seurat')` | 84.27 | True |
| pbmc10k_v3 | Python | `anndata.read_h5ad` | 0.88 | True |
| pbmc10k_v3 | Python | `scanpy.read_10x_h5` | 1.26 | True |
| pbmc10k_v3 | Python | `singlet.load` | 0.71 | True |
| pbmc10k_v3 | C++ | `pz2::Matrix::open + decode (member in memory)` | 0.07 | – |
| pbmc10k_v3 | R | `Seurat::Read10X_h5` | 3.78 | True |
| pbmc10k_v3 | R | `CreateSeuratObject(Read10X_h5)` | 5.04 | True |
| pbmc10k_v3 | R | `zellkonverter::readH5AD` | 1.88 | True |
| pbmc10k_v3 | R | `singlet::load(as='sce')` | 0.76 | True |
| pbmc10k_v3 | R | `singlet::load(as='seurat')` | 1.86 | True |

# Supplementary file 2: specification of the `.s1` format

for “Fewer Bits, Faster Cells: An AI-Ready Single-Cell Count Format Near the Limits of Size and Speed”


Zachary J. DeBruine


## 1 Format specification

This section specifies the `.s1` sample object, its members, the packs they reference and the study manifest that lists the objects of a study.

All integers are unsigned and little-endian unless stated otherwise. $\lambda(x) = \lfloor \log_2 x \rfloor$ for $x \geq 1$. $\mathrm{LEB}(x)$ is unsigned LEB128 (7 bits per byte, least significant group first, bit 7 set on every byte but the last); readers must reject an encoding longer than 10 bytes or one that runs past its stream. The zigzag map on a 64-bit signed $d$ is $\mathrm{zz}(d) = (2d) \oplus (d \gg 63)$ (arithmetic shift). A *STREAM* is `u32 raw_len`, `u32 zstd_len`, then one zstd frame of `zstd_len` bytes that must decompress to exactly `raw_len` bytes. An empty payload is stored as `0,0` with no frame; readers must reject a STREAM in which exactly one length is zero. Reference writers record the content size and omit the zstd checksum; the level (19 by default) is a writer choice, and frame bytes can differ between zstd versions. CRC-32 is that of ISO 3309 and zlib (reflected polynomial `0xEDB88320`, initial value and final XOR `0xFFFFFFFF`). $\mathrm{digest16}(b)$ is the first 16 bytes of $\mathrm{SHA\text{-}256}(b)$; *hex* is lowercase hexadecimal, so a digest16 is written as 32 hex digits. Text is UTF-8. A *NUL-joined* list is the concatenation of its strings, each followed by one zero byte; a *NUL-separated* list has one zero byte between consecutive strings and none at the end. *Canonical JSON* is a JSON value encoded in UTF-8 with object keys sorted by code point, no whitespace between tokens, and non-ASCII characters written as UTF-8 rather than escaped.

### 1.1 The sample object

A sample object is a 64-byte file header, a member table, and the member bodies (Tables 1 and 2). It is immutable and content addressed: it is published under the key `s1/s/<GSM>/<h>.s1`, where `<h>` is the hex of $\mathrm{digest16}$ of the whole object, and the study manifest (Section 1.11) lists its length and full SHA-256.

Table 1: `.s1` file header (64 bytes).

| Offset | Size | Field | Value and reader rule |
|---:|---:|---|---|
| 0 | 8 | `magic` | ASCII `SINGLET2`; other values rejected |
| 8 | 2 | `version` | 1; other values rejected |
| 10 | 2 | `flags` | writers must write 0; readers may ignore the field |
| 12 | 4 | `n_members` | number of member-table entries |
| 16 | 8 | `table_off` | 64; other values rejected |
| 24 | 8 | `table_len` | byte length of the member table; `table_off` $+$ `table_len` $\leq$ `file_len` |
| 32 | 8 | `file_len` | byte length of the object; a reader that knows the true length must reject a mismatch |
| 40 | 16 | `sample_id` | ASCII, at most 16 bytes, NUL padded |
| 56 | 8 | reserved | zero |

**Layout rules.** The first body starts at $\lceil (64 + \texttt{table_len})/64 \rceil \cdot 64$; every body starts at a multiple of 64, in table order, separated by zero padding; the object ends at the end of the last body (no trailing padding). A member with no body (kind 4, or an empty body) has $\texttt{off} = \texttt{len} = 0$. A reader must reject an object whose member table does not parse to exactly `table_len` bytes, has duplicate names, a kind-4 entry with a body, a body that is not 64-byte aligned, a non-empty body that starts inside the header or table, or a body that runs past `file_len`. Writers must write `meta` as canonical JSON. Decoding a body never depends on `meta`; two keys carry meaning for the logical content, `recipe` of kind 4 (Section 1.1) and `names.rows.member` of kind 1 (Section 1.10).

Table 2: Member-table entry ($52 +$ `name_len` $+$ `meta_len` bytes). Entries follow each other with no padding.

| Offset | Size | Field | Meaning |
| --- | --- | --- | --- |
| 0 | 2 | `name_len` | length of `name` in bytes |
| 2 | $\ell$ | `name` | UTF-8, unique within the object (e.g. `exon_counts.1pz`, `cells`) |
| $2 + \ell$ | 1 | `kind` | member kind, Table 3 |
| $3 + \ell$ | 1 | `flags` | bit 0: regenerates a member of the legacy bundle; bit 1: needed to build AnnData; others 0 |
| $4 + \ell$ | 8 | `off` | offset of the body from the object start (0 when there is no body) |
| $12 + \ell$ | 8 | `len` | body length (0 when there is no body) |
| $20 + \ell$ | 8 | `out_len` | length of the regenerated bytes (kinds 3, 4, 5), else 0 |
| $28 + \ell$ | 4 | `crc32` | CRC-32 of the regenerated bytes (kinds 3, 4, 5), else 0 |
| $32 + \ell$ | 16 | `digest` | digest16 of the member’s canonical content, Table 3 |
| $48 + \ell$ | 4 | `meta_len` | length of `meta` |
| $52 + \ell$ | $\mu$ | `meta` | JSON object (UTF-8), empty when $\mu = 0$ |

Table 3: Member kinds. “Regenerated bytes” are the bytes of the legacy bundle member that the entry stands for.

| Kind | Name | Body | `digest` |
| --- | --- | --- | --- |
| 1 | matrix | one matrix member (Section 1.2) | canonical matrix digest (Section 1.8); equals the digest in the member header |
| 2 | cells | cells table (Section 1.9), one row per matrix column | cells-table digest (Section 1.9) |
| 3 | stored | one zstd frame that decompresses to the regenerated bytes | digest16 of the regenerated bytes |
| 4 | derived | none; `meta` holds `recipe`, `params`, `needs` (Section 1.1) | digest16 of the regenerated bytes, or the canonical matrix digest when the member is a legacy matrix |
| 5 | raw | the regenerated bytes as they are (written instead of kind 3 when zstd does not shrink them) | digest16 of the bytes |

**Reserved `meta` keys.** Table 4 lists the keys that writers use in `meta`. A writer must not give a listed key another meaning; a reader must ignore keys it does not recognize. Apart from the two keys named under *Layout rules*, the keys only record provenance and copies of values that the body also holds.

**Derived members and recipes.** A kind-4 member has no body. `meta.recipe` is a versioned recipe id (an id never changes behavior; a change of behavior gets a new id), `meta.params` its parameters (a JSON object) and `meta.needs` its inputs (member names, cells columns as `cells:`*column*, packs as `pack:`*role*, or auxiliary members named `matrix:`, `blob:` or `vector:`*name*). A writer must emit a derived entry only after running the recipe on that very sample and comparing the output with the original, and stores the member (kind 3 or 5) otherwise. `out_len` and `crc32` describe the regenerated bytes when the comparison was byte for byte, and are 0 when only the canonical matrix was compared (`meta.bytes_exact` false). *Recipes.* A reader need not implement any recipe. A reader that does not implement the recipe named by a kind-4 entry must report that member as unavailable and must not return other bytes in its place; it must still read every other member, since members of kinds 1, 2, 3 and 5 decode without recipes. A reader that does implement the recipe may check the result against `out_len` and `crc32` when they are non-zero, or against `digest`. Table 5 lists the recipe ids of the reference implementation.

## 1.2 The matrix member

A matrix member holds one matrix in compressed sparse column (CSC) form: $m$ rows (features), $n$ columns (barcodes or cells) and $nnz$ stored entries, cut into column chunks that decode independently. Offsets in this section are relative to the member start. Byte order of the parts:

header (256) | `chunk_index` | `tables` | `rows` | `chunks` | `cols` | `kv` | `extra`.

Writers pack the sections back to back without padding; a section of length 0 has the offset it would have had. Two codecs share this container: codec 1 (lane rANS, Sections 1.3–1.6) and codec 2 (generic, Section 1.7).

A reader must reject a header with a wrong magic, version, CRC, codec, value type or names kind, with `rows_kind` $= 3$, with a non-empty section outside $[256, \texttt{total_len}]$, with $\texttt{chunk_index.len} \neq 24(\texttt{n_chunks} + 1)$, with codec 1 and $m \geq 2^{21}$, or with a `row_order` that does not match the codec. For codec 1 it must also reject $L \notin \{16, 32, 64\}$, $p_b$ or $p_v$ outside $[8, 12]$, and `ctx_kind` $> 4$.

Table 4: Reserved keys of the member `meta` object.

| Key | Kinds | Meaning |
| --- | --- | --- |
| `names` | 1 | object {`rows`, `cols`}; each is `"inline"`, `"none"`, `"cells"` (columns), {`pack`: id, `member`: `exon`, `intron` or `genes`} (rows), {`pack`: id} (columns), or {`junctions`: id, `build`} (rows that are junction ids); ids are 32 hex digits |
| `m`, `n`, `nnz`, `chunk_cols` | 1 | copies of the member-header fields |
| `legacy_vt_code` | 1, 4 | value-type code of the legacy matrix |
| `legacy_size`, `legacy_crc32` | 1 | size and CRC-32 of the legacy bundle member the matrix replaces |
| `modality` | 1 | `"counts"` in objects written by `write_s1` |
| `aux` | 1, 3, 5 | `true`: an auxiliary member, present only as the input of a recipe |
| `of` | 3, 5 | name of the matrix member that a `.local` or `.legacy_order` member belongs to (Section 1.10) |
| `zstd_level` | 3 | zstd level of the body |
| `note` | 3, 5 | why the writer stored the bytes instead of coding or deriving them |
| `n_rows`, `columns` | 2 | row count and column names of the cells table |
| `whitelist` | 2 | hex id of the barcode whitelist pack of the sample, or `null` |
| `called_source` | 2 | origin of the `called` column: `"cell_calls.tsv"` or `"all"` |
| `called_ed` | 2 | parameters of the cell call stored in the `called_ed` columns |
| `labels` | 2 | `annot_version`, `model_version`, `columns` and `cell_type` of the label columns |
| `ctx` | 2, 4 | sample facts given to recipes (`reference_build`, `protocol_name`) |
| `recipe`, `params`, `needs` | 4 | recipe id, its parameters and its inputs (Section 1.1) |
| `pipeline` | 4 | `git_sha` and `singlet_version` of the pipeline run |
| `bytes_exact` | 4 | `true` when `out_len` and `crc32` describe the regenerated bytes |

Table 5: Recipe ids of the reference implementation.

| Recipe id | Regenerates |
| --- | --- |
| `psi-v1-rint`, `psi-v1-trunc`, `psi-v1-stub` | `splice_psi.1pz` from `sj_counts.1pz` (PSI rounded, truncated, or the constant stub) |
| `cellcalls-v1` | `cell_calls.tsv` from the cells table |
| `tsvcols-v1` | per-cell TSV files from typed cells-table columns |
| `whitelist-sorted-v1` | STARsolo `raw/barcodes.tsv`, the sorted protocol whitelist |
| `features-v1` | STARsolo `features.tsv` from the gene table |
| `mtx-text-v1`, `mtx-filter-v1` | STARsolo `matrix.mtx` text from a matrix; the filtered matrix and barcodes from the raw matrix and the called set |
| `ambient-v1` | `ambient_profile.tsv` from an integer vector |
| `geneexpr-v1` | `gene_expression.tsv` (count, effective length, TPM, FPKM) |
| `splice-events-v1` | `splice_events.tsv` from the junction names |
| `vocab-json-v1` | the study-level `feature_vocab.json` from the vocabulary pack |
| `stub-v1` | the 151-byte $0 \times 0$ `.1pz` stub |

Table 6: Matrix member header (256 bytes). Bytes 194–251 are reserved and zero.

| Offset | Size | Field | Value and reader rule |
|---:|---:|---|---|
| 0 | 4 | `magic` | ASCII `PZ2M` |
| 4 | 2 | `version` | 1 |
| 6 | 2 | `codec` | 1 = lane rANS, 2 = generic; other values rejected |
| 8 | 4 | $m$ | rows; codec 1 requires $m \leq 2^{21} - 1$ |
| 12 | 4 | $n$ | columns |
| 16 | 8 | $nnz$ | stored entries (explicit zero values count) |
| 24 | 1 | `value_type` | 1 u8, 2 u16, 3 u32, 4 f32; other values rejected |
| 25 | 1 | `row_order` | 1 = class order (required for codec 1), 0 = canonical (required for codec 2) |
| 26 | 1 | `classes_per_octave` | $\kappa \in [0, 8]$; not needed to decode (the decoder uses the stored keys) |
| 27 | 1 | `flags` | bit 0: value type 4 coded as integers (Section 1.2); other bits 0 |
| 28 | 4 | `chunk_cols` | nominal maximum columns per chunk; readers must not rely on it |
| 32 | 4 | `n_chunks` | number of chunks |
| 36 | 1 | `lanes` | $L \in \{16, 32, 64\}$ (codec 1; ignored by codec 2) |
| 37 | 1 | `prob_bits` | $p_b \in [8, 12]$, precision of the gap table TG (codec 1) |
| 38 | 1 | `value_prob_bits` | $p_v \in [8, 12]$, precision of the residual table TR (codec 1) |
| 39 | 1 | `ctx_kind` | context configuration 0–4 (codec 1), Table 7 |
| 40 | 8 | `row_names_id` | pack id prefix when `rows_kind` is 1 or 2, else zero |
| 48 | 8 | `col_names_id` | pack id prefix when `cols_kind` is 1 or 2; bytes `43 45 4C 4C 53 00 00 00` (ASCII CELLS and three NULs) when it is 3; else zero |
| 56 | 16 | `digest` | canonical digest (Section 1.8); all zero if the writer did not compute it |
| 72 | 112 | sections | 7 pairs {`u64 off`, `u64 len`} in the order `rows`, `cols`, `kv`, `tables`, `chunk_index`, `chunks`, `extra` |
| 184 | 8 | `total_len` | byte length of the member |
| 192 | 1 | `rows_kind` | names kind of the rows, 0–4 except 3 |
| 193 | 1 | `cols_kind` | names kind of the columns, 0–4 |
| 252 | 4 | `header_crc` | CRC-32 of bytes 0–251 |

**Chunk index.** $\texttt{n_chunks} + 1$ records of 24 bytes: `u64 off` (relative to the start of `chunks`), `u32 len`, `u32 first_col`, `u64 nnz_before`. Chunk $c$ holds columns $[\texttt{first_col}_c, \texttt{first_col}_{c+1})$ and $\texttt{nnz_before}_{c+1} - \texttt{nnz_before}_c$ entries in bytes $[\texttt{off}_c, \texttt{off}_c + \texttt{len}_c)$. The last record is a sentinel $\{\texttt{chunks.len}, 0, n, nnz\}$. A reader must check that record 0 is $\{0, \cdot, 0, 0\}$, that `first_col` strictly increases, `nnz_before` does not decrease, $\texttt{off}_{c+1} = \texttt{off}_c + \texttt{len}_c$, and the sentinel. Chunks may have different widths; the chunk of column $j$ is the largest $c$ with $\texttt{first_col}_c \leq j$ (binary search).

**Side sections.** `tables` (codec 1 only, else empty): three STREAMs holding the tables TC, TG, TR (Section 1.6). `rows` (codec 1 only, else empty): one STREAM whose payload is $\mathrm{LEB}(key_0) \cdots \mathrm{LEB}(key_{m-1})$, the row keys in canonical row order (Section 1.3); exactly $m$ values below $2^{32}$, no trailing bytes. `cols` and `extra` hold the column and the row names, by names kind: 0 *Inline*, one STREAM of the NUL-joined names (exactly $n$, resp. $m$, names); 1 *Pack*, the names are the pack's list in pack order, empty section; 2 *PackSubset*, one STREAM of $\mathrm{LEB}(\mathrm{zz}(i_t - i_{t-1}))$ for $t = 0, 1, \ldots$ with $i_{-1} = 0$, name $t$ being entry $i_t \in [0, 2^{32})$ of the pack's list; 3 *Cells* (columns only), the barcode column of the sample's `cells` member, empty section; 4 *None*, no names. Section 1.10 defines the list of a pack and the barcode column. `kv` is empty or `u32 npairs` followed by one STREAM of NUL-joined `key`, `value` strings, ascending by the bytes of the key.

**Prefix and range planning.** The *prefix* is header, `chunk_index`, `tables` and `rows`: bytes $[0,\ 256 + 24(\texttt{n_chunks} + 1) + |\texttt{tables}| + |\texttt{rows}|)$, the maximum end of those sections. It is all a reader needs to plan and decode any set of columns; names and key/values lie after the chunks. To read a set $J$ of columns a reader (i) fetches the prefix (how much it fetches up front is a reader choice); (ii) maps each $j \in J$ to its chunk; (iii) merges consecutive chunk ids into runs $[c_0, c_1]$ (the reference client also merges runs whose gap is small); (iv) fetches, for each run, the one contiguous range $[\texttt{chunks.off} + \texttt{off}_{c_0},\ \texttt{chunks.off} + \texttt{off}_{c_1+1})$, shifted by the member's offset in the object (from the member table or the manifest); (v) decodes each chunk and keeps the wanted columns. A chunk's column counts (Section 1.6) decode alone and give exact output sizes.

**Chunk boundaries and limits.** A reader must accept any chunk with fewer than $2^{28}$ entries and must reject a chunk whose column counts reach $2^{28}$ or do not sum to its count from the chunk index. Chunk widths are writer choices. Starting at column $j$, the reference writer takes $e = \min(n,\ j + \texttt{chunk_cols})$; if the chunk would hold more than $B$ entries it ends instead at the last column boundary $k \leq e$ that keeps at most $B$ entries, but after at least one column; it then halves the width while the chunk holds more than $2^{27}$ entries and spans more than one column. The default budget is $B = 49{,}152$ (a single column with more entries is a chunk of its own; objects written without a budget have fixed-width chunks), and the default

`chunk_cols` is the power of two $c \in [128, 4096]$ obtained by doubling $c = 128$ while $1.414\,c < 49{,}152/\max(nnz/n, 1)$ (1024 when $n$ or $nnz$ is 0).

**Values.** Both codecs code unsigned 32-bit *coded values*. For value types 1–3 the coded value is the count itself; writers must not store a value above the range of the declared type, and readers may omit that check. For value type 4 with `flags` bit 0 set, every entry is a non-negative integer $v < 2^{24}$ whose binary32 bit pattern round-trips (excluding `-0.0` and NaN) and the coded value is $v$; with bit 0 clear (codec 2 only) the coded value is the binary32 bit pattern. Explicit zero values are legal in both codecs. Codec 1 accepts every coded value below $2^{32}$ and value types 1–3 or 4 with bit 0; codec 2 accepts every value type. Empty matrices ($m$, $n$ or $nnz$ zero) are legal. *Feature limit.* Codec 1 represents at most $m = 2^{21} - 1 = 2{,}097{,}151$ rows (features). A writer must code a matrix with $m \geq 2^{21}$ rows with codec 2, which accepts any $m \leq 2^{32} - 1$.

## 1.3 Row order (codec 1)

Codec 1 stores rows in *class order*. For canonical row $i$ with $cnt_i$ entries in the whole matrix the writer stores

$$key_i = \begin{cases} 0 & cnt_i = 0, \\ cnt_i & \kappa = 0, \\ 1 + \kappa\,\lambda(cnt_i) + \left\lfloor \kappa\,(cnt_i - 2^{\lambda(cnt_i)})/2^{\lambda(cnt_i)} \right\rfloor & \text{otherwise,} \end{cases} \tag{1}$$

($\kappa$ = `classes_per_octave`, 4 by default, so four classes per doubling of $cnt$) in the `rows` section. The decoder derives the permutation from the stored keys: stored id $s$ is the rank of canonical row $i$ when rows are sorted by key descending and, within a key, by canonical id ascending (a stable sort), and $\pi(s) = i$. Any key vector therefore defines a valid permutation, and the keys are all that is stored. Codec 1 works in stored ids throughout. A decoder offers *native* output (stored ids, ascending in every column, plus $\pi$) and *canonical* output (ids mapped through $\pi$, then each column sorted ascending; ids are unique within a column), which is the original matrix. For codec 2 the two are identical and $\pi$ is the identity.

## 1.4 Symbolization (codec 1)

**Log-linear classes.** Every $x < 2^{32}$ is split into a class $\gamma(x) \in [0, 123]$ and $b(\gamma)$ extra bits:

$$\begin{gathered} \gamma(x) = \begin{cases} x & x < 8, \\ 4\lambda(x) - 4 + \left(\lfloor x/2^{\lambda(x)-2} \rfloor \bmod 4\right) & x \geq 8, \end{cases} \qquad b(\gamma) = \max(\lfloor \gamma/4 \rfloor - 1,\, 0), \\ \beta(\gamma) = \left((\gamma \bmod 4) + 4\,[\gamma \geq 4]\right) 2^{b(\gamma)}, \qquad x = \beta(\gamma(x)) + \epsilon, \quad 0 \leq \epsilon < 2^{b(\gamma(x))}. \end{gathered} \tag{2}$$

Classes 0–7 are exact, then four per octave; class 123 ends at $2^{32} - 1$, so the classes cover every 32-bit value. Extra fields of up to 29 bits are coded as raw fields inside the rANS state (Section 1.6); a field wider than 16 bits is split into its low 16 bits, decoded first, and its high $b - 16$ bits.

**Entries to symbols.** Walk a column's entries in ascending stored id with $P = 0$ at the column start. For the entry with stored id $r$ and coded value $v$, the gap is $g = r - P \geq 0$, the flag is $\phi = [v \neq 1]$, the gap symbol is $\sigma = 2\gamma(g) + \phi \in [0, 247]$ with extra bits $\epsilon(g)$, and then $P \leftarrow r + 1$. If $\phi = 1$ the *residual* $q = 0$ for $v = 0$ and $q = v - 1$ for $v \geq 2$ is coded as its class $\rho = \gamma(q) \in [0, 123]$ and extra bits $\epsilon(q)$. The decoder inverts this as $v = 1$ if $\phi = 0$, else $v = 0$ if $q = 0$ and $v = q + 1$ otherwise. A chunk also codes the entry count $k_j$ of each of its columns as $\gamma(k_j)$ and $\epsilon(k_j)$. The alphabets are 124 (TC, column-count classes), 248 (TG, gap symbols) and 124 (TR, residual classes).

## 1.5 Context model (codec 1)

Contexts use only quantities the decoder knows before the symbol: the entry count $k$ of the current column and the position reached in the stored row order. With

$$\begin{aligned} \kappa_{\text{raw}}(k) &= \lambda(k + 1), \qquad d(k) = \min\left(\lfloor 11\,\kappa_{\text{raw}}(k)/32 \rfloor,\, 3\right), \\ \text{pos}(p) &= 2\lambda(p + 2) + \left(\lfloor (p + 2)/2^{\lambda(p+2)-1} \rfloor \bmod 2\right) - 2 \qquad \text{(two buckets per octave of } p + 2\text{),} \end{aligned} \tag{3}$$

the gap symbol of an entry is coded in TG context

$$\xi_G = \min\big(\kappa_{\text{raw}}(k) \gg s_k,\ k_{\max}\big)\,(c_{\max} + 1) + \min\big(\text{pos}(P) \gg s_p,\ c_{\max}\big), \tag{4}$$

where $P$ is the previous stored id of the column plus one (0 at the column start) and $(s_p, c_{\max}, s_k, k_{\max})$ come from `ctx_kind` (Table 7). The residual class of an entry with stored id $r$ is coded in TR context

$$\xi_R = 4\min\big(\lfloor \text{pos}(r)/2 \rfloor,\ 20\big) + d(k) \in [0, 83]. \tag{5}$$

Column counts use the single context of TC. $\text{pos}(0) = 0$ and $\text{pos}(r) \leq 41$ for $r < 2^{21}$, so the 21 position buckets of TR cover every row of a codec-1 matrix.

Table 7: Context configurations of codec 1 (`ctx_kind`) and the size of each entropy table.

| `ctx_kind` | $s_p$ | $c_{\max}$ | $s_k$ | $k_{\max}$ | TG contexts $(c_{\max} + 1)(k_{\max} + 1)$ |
|---|---|---|---|---|---|
| 0 | 0 | 39 | 0 | 11 | 480 (40 position × 12 depth classes) |
| 1 | 0 | 39 | 1 | 5 | 240 |
| 2 | 1 | 19 | 1 | 5 | 120 |
| 3 | 0 | 39 | 0 | 0 | 40 (position only) |
| 4 | 1 | 19 | 0 | 0 | 20 (position only) |

TC: 1 context, 124 symbols, 12 probability bits. TG: contexts as above, 248 symbols, $p_b$ bits. TR: 84 contexts, 124 symbols, $p_v$ bits.

The reference writer uses `ctx_kind` 0 when $nnz \geq 2 \times 10^6$ and otherwise the kind with the smallest estimated gap-stream size (ideal static code length plus extra bits plus serialized TG), the lowest kind on ties. One set of three tables serves the whole member.

## 1.6 rANS coding (codec 1)

**State and renormalization.** Each coder state $X$ is a 32-bit unsigned integer kept in $[2^{16}, 2^{32})$; renormalization moves one 16-bit word. To decode a symbol from a table of precision $p$ in context $\xi$, with $u = X \bmod 2^p$ and the symbol $s$ whose slots $[C_s, C_s + f_s)$ contain $u$:

$$X \leftarrow f_s \lfloor X/2^p \rfloor + u - C_s; \qquad \text{if } X < 2^{16}:\ X \leftarrow 2^{16} X + w, \tag{6}$$

where $w$ is the next unread little-endian `u16` of the stream (the *refill*). A raw field of $b \leq 16$ bits is $\epsilon = X \bmod 2^b$, then $X \leftarrow \lfloor X/2^b \rfloor$ and a refill; $b = 0$ reads nothing. A field of $17 \leq b \leq 32$ bits is a 16-bit field followed by a $(b - 16)$-bit field, $\epsilon = \epsilon_{\text{lo}} + 2^{16}\epsilon_{\text{hi}}$. One refill always restores $X \geq 2^{16}$. *Encoder.* Symbols are pushed in exact reverse decode order; before pushing $s$, if $X \geq f_s\, 2^{32-p}$ the encoder emits $X \bmod 2^{16}$ and sets $X \leftarrow \lfloor X/2^{16} \rfloor$; then $X \leftarrow 2^p \lfloor X/f_s \rfloor + (X \bmod f_s) + C_s$. A raw field of $b \geq 1$ bits emits a word when $X \geq 2^{32-b}$ and then sets $X \leftarrow 2^b X + \epsilon$. Every state starts at $X = 2^{16}$; the emitted words, reversed, form the word stream and the final encoder states are stored as the decoder's initial states.

**Chunk stream.** Each codec-1 chunk is the byte string

$$\text{LEB}(n_{wc})\ \text{LEB}(n_w)\ \ \texttt{u32}\, X^c\ \ \texttt{u16}\, w^c[n_{wc}]\ \ \text{LEB}(\mathit{pp0})^*\ \ \texttt{u32}\, X[L]\ \ \texttt{u16}\, w[n_w].$$

*Column counts.* Starting from $X = X^c$ and reading the $n_{wc}$ words $w^c$, for each of the chunk's $n_c$ columns in order decode a TC symbol $\gamma$ ($p = 12$), then $b(\gamma)$ raw bits, and set $k_j = \beta(\gamma) + \epsilon$. Afterwards $X$ must equal $2^{16}$, exactly $n_{wc}$ words must have been read, the running sum of the $k_j$ must stay below $2^{28}$, and $N = \sum_j k_j$ must equal the chunk's count from the index; a reader must reject the chunk otherwise.

*Lanes.* The chunk's $N$ entries, in column-major stored order (element $e$), are split into $L$ contiguous slices: with $S = \lfloor N/L \rfloor$ and $t = N \bmod L$, lane $l$ owns elements $e_0(l) = lS + \min(l, t)$ to $e_0(l) + \mathit{cnt}(l) - 1$ with $\mathit{cnt}(l) = S + [l < t]$, and the chunk takes $\mathit{steps} = S + [t > 0]$ steps. A slice may start inside a column and may span several columns. For lane $l$ with $\mathit{cnt}(l) > 0$ let $j$ be the column holding $e_0(l)$ and $o$ the offset of $e_0(l)$ in it. The lane starts with $\mathit{rem} = k_j - o$, column count $k = k_j$ (contexts always use the full count of the column), and $P = \mathit{pp0}$ if $o > 0$, else 0. The $\mathit{pp0}$ values (the stored id of the previous entry of that column, plus one) are stored for the lanes with $o > 0$, in ascending lane order. The lane's initial state is $X[l]$; lanes with $\mathit{cnt}(l) = 0$ keep $X[l] = 2^{16}$, and all $L$ states are present even when $N = 0$. The bytes after the $\mathit{pp0}$ values must hold at least $4L + 2n_w$ bytes.

*Decode schedule.* For $s = 0, \ldots, steps - 1$, the phases below run in this order, each visiting lanes $l = 0, \ldots, L - 1$ in ascending order and skipping lanes with $s \geq cnt(l)$; every operation is followed at once by its refill, so the shared word stream is consumed in (step, phase, lane) order:

- A decode $\sigma$ from TG in context $\xi_G$ (Eq. 4) with $p = p_b$; $\gamma = \lfloor \sigma/2 \rfloor$, $\phi = \sigma \bmod 2$;
- B read $\min(b(\gamma), 16)$ raw bits; **B2** if $b(\gamma) > 16$, read $b(\gamma) - 16$ more; then $r = P + \beta(\gamma) + \epsilon$;
- C1 if $\phi$: decode $\rho$ from TR in context $\xi_R$ (Eq. 5, with this $r$) with $p = p_v$;
- C2 if $\phi$: read $\min(b(\rho), 16)$ raw bits; **C3** if $\phi$ and $b(\rho) > 16$, read $b(\rho) - 16$ more; $q = \beta(\rho) + \epsilon$;
- E emit stored id $r$ and value $v$ at element $e_0(l) + s$; $P \leftarrow r + 1$; $rem \leftarrow rem - 1$; if $rem = 0$ and $s + 1 < cnt(l)$, move to the next column with $k > 0$: $rem \leftarrow k$, $P \leftarrow 0$.

B2 and C3 are separate phases (all lanes’ B before any lane’s B2). Afterwards the word pointer must be exactly at the end of $w[n_w]$ and every state must equal $2^{16}$; a reader must reject the chunk otherwise, and may stop decoding as soon as the pointer passes the end. A reader must reject a decoded id $r \geq m$ before using it as an index (Table 10). Writers must not leave bytes after $w[n_w]$; readers may ignore such bytes.

**Frequency tables.** The `tables` section holds three STREAMs, TC then TG then TR. Each payload is $\mathrm{LEB}(n_{\mathrm{used}})$ followed, for each used context $\xi$ in increasing order, by $\mathrm{LEB}(\xi - \xi_{\mathrm{prev}})$, $\mathrm{LEB}(n_{\mathrm{sym}})$ and, for each symbol with non-zero frequency in increasing order, $\mathrm{LEB}(s - s_{\mathrm{prev}})\,\mathrm{LEB}(f_s)$, with $\xi_{\mathrm{prev}} = s_{\mathrm{prev}} = 0$ before the first. A reader must reject: $n_{\mathrm{used}}$ above the context count; a zero delta after the first context or symbol; a context or symbol out of range; $n_{\mathrm{sym}} = 0$ or above the alphabet size; $f_s = 0$ or $f_s > 2^p - 1$; or frequencies of a context that do not sum to exactly $2^p$. $C_s$ is the sum of the frequencies of the smaller symbols of the context. Contexts not listed have no symbols; a valid stream never uses them. *Quantization.* The writer counts symbols over the whole member, then for counts $c_i$ with total $T$ sets $f_i = \max(1, \lfloor c_i 2^p / T \rfloor)$ for $c_i > 0$; while $\sum f < 2^p$ it adds one to the first symbol maximizing $c_i(\ell(f_i + 1) - \ell(f_i))$, while $\sum f > 2^p$ it removes one from the first symbol with $f_i > 1$ minimizing $c_i(\ell(f_i) - \ell(f_i - 1))$, where $\ell$ is a fixed Q32 table of $\log_2$ and the products are compared in IEEE-754 binary64. A context with a single symbol $s$ gets $f_s = 2^p - 1$ and frequency 1 for symbol 0 (or 1 if $s = 0$).

## 1.7 Codec 2 (generic fallback)

Codec 2 stores canonical row ids (`row_order` $= 0$; `tables` and `rows` empty). A chunk is three STREAMs: *counts*, $\mathrm{LEB}(k_j)$ for each column; *gaps*, for each column and entry $\mathrm{LEB}(r - r_{\mathrm{prev}} - 1)$ with $r_{\mathrm{prev}} = -1$ at the column start; *values*, $\mathrm{LEB}(v)$ per entry for value types 1–3 and for type 4 with `flags` bit 0, or the 4-byte bit pattern of each value otherwise. A reader must check that the counts sum to the index count, every id is below $m$, every count and value is below $2^{32}$, no stream payload has trailing bytes, and (raw f32) the value stream has $4N$ bytes. With codec `auto` the writer uses codec 1 when $m \leq 2^{21} - 1$ and the values are not raw f32; it also builds the codec-2 member when the codec-1 member is smaller than 65,536 bytes and keeps whichever is strictly smaller. Codec 2 is used otherwise.

**Integrity of codec-2 chunks.** A codec-2 chunk has no checksum and no end state, and its zstd frames are written without the zstd content checksum. What applies to it is the STREAM length rules (each frame must decompress to exactly its `raw_len`), zstd’s own frame validation, LEB128 bounds, and the checks above. These detect truncation, a change of any length field, and corruptions that break the LEB128 or zstd structure or produce an id of $m$ or more. A corruption inside a frame that still decodes to well-formed streams of the stated lengths yields wrong ids or values that only the canonical digest (Section 1.8) detects.

## 1.8 Canonical digest

The canonical digest is $\mathrm{digest16}$ of the byte string: the 9 ASCII bytes `PZ2CANON1`; `u32` $m$, `u32` $n$, `u64` $nnz$, `u8` `value_type`; for each column $j = 0, \ldots, n - 1$: `u32` $k_j$, then the $k_j$ canonical row ids as `u32` in ascending order, then their $k_j$ values as `u32` (types 1–3: the count; type 4: the binary32 bit pattern); `u32` number of row names and the NUL-joined row names; the same for column names; then for each key/value pair in ascending byte order of the key: key, NUL, value, NUL (no count). Names are the *logical* names (Section 1.10), also when they are stored as a pack or cells reference, and a matrix with names kind 4 hashes a count of 0. For a matrix whose rows are junction ids with a `.legacy_order` member (Section 1.10), the digest is that of the logical matrix in the legacy row order. An all-zero digest means “not computed”.

## 1.9 The cells table (kind 2)

The cells table holds one row per matrix column of the sample, in matrix column order, stored column by column. Offsets in this section are relative to the member start. Layout: magic `CEL2`, `u16 version` (1; other values rejected), `u16 n_cols`, `u32 n_rows`, then `n_cols` directory entries {`u16 name_len`, `name` (UTF-8), `u8 dtype`, `u8 enc`, `u64 off`, `u64 len`}, then the column bodies. Column names are unique. Each non-empty body starts at a multiple of 64, in directory order, separated by zero padding; the table ends at the end of the last body; an empty body has `off` = `len` = 0. Table 8 gives the body of each `dtype`. Bit packing writes value $t$ of a $b$-bit array at bit positions $tb, \ldots, tb + b - 1$, least significant bit first, and bit position $p$ is bit $p \bmod 8$ of byte $\lfloor p/8 \rfloor$; unused bits of the last byte are zero.

Table 8: Cells-table column types and bodies. `enc`: 0 raw, 1 one zstd frame of the raw bytes, 2 one zstd frame of the wrapping first differences (value 0 itself, then $x_i - x_{i-1}$ modulo $2^w$ for a $w$-bit type).

| `dtype` | Type | `enc` | Body |
|---|---|---|---|
| 1, 2, 3, 4 | u8, u16, u32, i32 | 0, 1, 2 | `n_rows` little-endian values |
| 5, 6 | f32, f64 | 0, 1 | `n_rows` little-endian IEEE-754 values |
| 7 | bool | 0, 1 | bit-packed, one bit per row ($\lceil \texttt{n_rows}/8 \rceil$ bytes) |
| 8 | string | 0, 1 | NUL-joined UTF-8 strings |
| 9 | barcode | 0 | `u8 mode`, then: mode 0, one zstd frame of the NUL-joined barcodes (no frame when `n_rows` = 0); mode 1, an 8-byte whitelist pack id prefix, `u8` $b$, and the bit-packed $b$-bit indices into the whitelist's list (Section 1.10); mode 2, `u8` $k \in [1, 32]$ and the bit-packed $2k$-bit codes of $k$-base barcodes, coded as in a whitelist pack |

A reader must reject a column whose decoded length differs from `n_rows`, an unknown `dtype`, and an unknown barcode mode; it may read only the columns it needs. A writer must use only the `dtype`–`enc` pairs of Table 8. The reference writer keeps for each numeric column the smallest encoding (the lowest `enc` on ties), mode 1 when a whitelist pack holds every barcode, with $b = \max(\lambda(W - 1) + 1, 1)$ for a whitelist of $W$ entries, mode 2 when all barcodes are $k$-base ACGT strings, and mode 0 otherwise.

**Columns.** A cells table written for a sample's count matrices carries the columns `barcode` (dtype 9), `called` (bool, the cell call) and the u32 columns `n_umi_exon`, `n_umi_intron` (column sums of the exon and intron count matrices) and `n_feat_exon`, `n_feat_intron` (their stored entries per column). Further columns are optional; the reference writer adds per-cell tables of the legacy bundle, `called_ed` (bool) and `called_ed_fdr` (f32, NaN for untested barcodes), and label columns. Matrices with `cols_kind` = 3 refer to the member named `cells`; their $n$ must equal its `n_rows`, and a reader must reject a mismatch.

**Cells-table digest.** The `digest` of a kind-2 entry is $\mathrm{digest16}$ of: the 10 ASCII bytes `CEL2CANON1`, then, for each column in ascending byte order of its UTF-8 name, the name, one NUL, the `dtype` byte and the logical values: numeric values little-endian in their type, bool as one byte (0 or 1) per row, strings and barcodes NUL-joined (barcodes as strings, also when coded against a whitelist).

## 1.10 Packs

Gene vocabularies, barcode whitelists and the splice-junction table are shared between samples in immutable *packs*, published as `s1/ref/<id>.pack`. A pack file is magic `SPK2`, `u16 version` (1; other values rejected), `u16 kind`, `u32 header_len`, the header (a canonical JSON object of `header_len` bytes) and the body (the rest of the file). The pack id is $\mathrm{digest16}$ of the whole file. Kinds: 1 row vocabulary, 2 barcode whitelist, 3 composite vocabulary, 4 junction segment, 5 junction table version. Each body is selected by the header field `coder` (kinds 1, 3, 4); a reader must reject an unknown kind or coder.

**Resolution.** A matrix stores the first 8 bytes of a pack id, and a mode-1 barcode column the same; a pack that references another pack stores its full 16-byte id. A reader resolves a prefix to the unique pack whose id starts with it (ambiguity is an error), locally or through the pack index `s1/ref/index.json`, and must check the pack's digest16 against its id (and, after a download, its SHA-256 and length against the index). The index is a JSON object {`format`: `"singlet-s1-packs"`, `version`: 1, `packs`: [...]}; each entry holds `id` (32 hex), `kind` (`vocab`, `whitelist`, `junction-segment` or `junction-version`), `bytes` and `sha256` (64 hex), and optionally `build`, `member`, `n`, `protocol`, `aliases`, `k` and `ship`.

**Integer streams.** Pack bodies use three containers. A *P-stream* is `u8 mode`, `u32` $n$, `u32 clen` and one zstd frame of `clen` bytes whose payload is LEB of the $n$ values (mode 0) or four byte planes of $n$ bytes each, byte 0 of every value first (mode 1). A *P-blob* is `u32 clen` and one zstd frame of `clen` bytes. A *J-stream* is `u8` $w \in [1, 4]$, `u32` $n$, `u32 clen` and one zstd frame whose payload is exactly $wn$ bytes: $w$ byte planes of the 32-bit values, low byte first; readers must reject another $w$ or payload length. In J-streams, $\mathrm{zz}_{32}(d) = (2d \bmod 2^{32}) \oplus (d \gg 31)$ for a 32-bit signed $d$, and differences are taken modulo $2^{32}$.

**Row vocabulary, coder `SVP0` (kind 1, `member exon`).** The header holds `build`, `member`, `coder`, `n` (exon names), `n_genes`, `n_intron` and `sha256_names` (hex SHA-256 of the NUL-joined exon names). The body is: ASCII `SVP0`; `u16` version 1, `u16` flags 0, `u8 prefix_len`, `u8 width`, `u16` $C$ (chromosomes), `u32` $G$ (genes), `u32` $E$ (exons); `u8 build_len` and the build string; the gene-id prefix (`prefix_len` bytes); the schema version (8 bytes, NUL padded); then in order the P-stream $d$ ($G$ values), the P-blob of gene kinds ($G$ bytes), the P-blob of the NUL-separated explicit symbols, the P-blob of the $C$ NUL-separated chromosome names, and the P-streams `gch` ($G$), `nex` ($G$), `gstart` ($G$), `elen` ($E$) and `egap` ($E - G$), with no trailing bytes. A reader must reject counts that differ from $G$, $E$ and $C$. Gene $g$ has number $u_0 = d_0$, $u_g = u_{g-1} + d_g + 1$, gene id $I_g$ = prefix followed by $u_g$ in decimal, left-padded with zeros to `width` digits, chromosome $c_g$ = chromosome name $\mathtt{gch}_g$, and $\mathtt{nex}_g + 1$ exons. Its symbol $y_g$ is empty (kind 0), $I_g$ (kind 1) or the next explicit symbol (kind 2, taken in gene order). Exons are numbered across genes in gene order; the first exon of gene $g$ starts at $\mathtt{gstart}_g$, exon $e$ ends at $t_e = s_e + \mathtt{elen}_e$, and the next exon of the same gene starts at $t_e + \mathtt{egap}$, the `egap` values being taken in order for every exon except the last of each gene. With $H_g = I_g\texttt{_}y_g\texttt{_}$, an optional tag $\tau$ (empty here) and decimal integers, the name of exon $e$ of gene $g$ is $H_g\,\tau\,c_g\texttt{:}s_e\texttt{-}t_e$ and the name of the intron after it is $H_g\,\texttt{intron_}\,\tau\,c_g\texttt{:}t_e\texttt{-}(t_e + \mathtt{egap}_e)$. The pack's *exon list* is every exon name in exon order, its *intron list* every intron name in the same order, and its *gene table* the pairs ($I_g$, $y_g$ for kind 2, else $I_g$).

**Derived and composite vocabularies.** Kind 1 with `coder SVPD` (`member intron`; header `build`, `n`, `derived_from`) has as body the 16-byte id of an `SVP0` pack; its list is that pack's intron list. Kind 3 (`coder SPKC`; header `build`, `member`, `n`, `sha256_names`) has the body `u8` $P$ and, for each part, a 16-byte pack id, `u8 tag_len` and a tag; its list is the concatenation, in part order, of each part's list for the composite's `member`, expanded with the tag $\tau$ (the outer tag followed by the part's tag when parts nest), and its gene table the concatenation of the parts' gene tables. The header field `n` is the length of the pack's list.

**Barcode whitelist (kind 2).** The header holds `k`, `n`, `protocol`, `names` (protocol aliases) and `sha256_names` (hex SHA-256 of the barcodes, each followed by a newline). The body is `u8` $k$, `u32` $n$, `u8 mode` (0; other values rejected), then one zstd frame of $\mathrm{LEB}(c_0)$, $\mathrm{LEB}(c_i - c_{i-1})$ for $i = 1, \ldots, n - 1$. The codes $c_i$ strictly increase; base $j$ of a barcode (from the first) is bits $2(k - 1 - j)$ and $2(k - 1 - j) + 1$ of its code, with A, C, G, T coded 0–3, so code order is lexicographic order. The pack's list is the $n$ barcodes in code order.

**Junction table (kinds 4 and 5).** A junction is $(\mathit{chrom}, \mathit{start}, \mathit{end})$ with the intron $[\mathit{start}, \mathit{end})$ in 0-based coordinates; its name is $\mathit{chrom}\texttt{:}\mathit{start}\texttt{-}\mathit{end}$ in decimal. A *segment* (kind 4, `coder JX1`; header `build`, `coords`, `id_lo`, `n`, `tier`, `chroms`) holds table ids $[\texttt{id_lo}, \texttt{id_lo} + n)$ in genomic order. Its body, a *segment body*, is `u32` $n$ and six J-streams: chromosome runs (pairs of an index into `chroms` and a row count), start differences ($\mathit{start}_i - \mathit{start}_{i-1}$, $\mathit{start}_{-1} = 0$), lengths ($\mathit{end} - \mathit{start}$), attributes (bits 0–1 strand: 0 unknown, 1 $+$, 2 $-$; bits 2–4 splice motif; bit 5 annotated; bit 6 donor and bit 7 acceptor at an annotated exon boundary), genes ($\mathrm{zz}_{32}$ of the differences of gene index $+1$ into the build's gene table, 0 for none, starting from 0), and transcript counts (saturating at 255). The run counts must sum to $n$. A *version* (kind 5; header `build`, `version`, `n`, `segments`; empty body) lists segments {`id`, `id_lo`, `n`, `tier`, `bytes`} that cover ids $[0, n)$ contiguously; a later version keeps every segment of an earlier one, so an id never changes meaning. Table id $t < n$ is row $t - \texttt{id_lo}$ of the segment that holds it; a reader fetches that segment by its full id and must check its digest16.

**Junction rows of a sample.** A matrix whose rows are junctions references a version with `rows_kind` $= 2$. Its pack indices strictly increase; an index $i < 2^{31}$ is table id $i$, and $i \geq 2^{31}$ is row $i - 2^{31}$ of the sample's own junction list, stored in the member *matrix*`.local` (kind 3 or 5): `u16` $C$, `u32 names_len`, the $C$ NUL-separated chromosome names (`names_len` bytes), then a segment body. When the member *matrix*`.legacy_order` (kind 3 or 5) is present, its body is one J-stream of $\mathrm{zz}_{32}(\mathit{perm}_r - \mathit{perm}_{r-1})$ with $\mathit{perm}_{-1} = 0$; *perm* must be a permutation of $[0, m)$, and the logical matrix is the stored one with stored row $r$ moved to row $\mathit{perm}_r$ (ids sorted again within each column), its names moved likewise.

**Names by reference.** The logical names of a matrix with names kind 1 or 2 come from the pack’s list as follows. Rows may reference a kind-1 or kind-3 vocabulary, whose list is its exon list (`member exon`) or intron list (`intron`); when the matrix’s `meta.names.rows.member` is `genes`, the list is instead the gene ids $I_g$ of the pack’s gene table, and a reader must use it. Rows may reference a kind-5 junction version with kind 2 only. Columns may reference a kind-2 whitelist; with kind 1 column $j$ is the $j$-th barcode of the list. A reader must reject a row reference to a whitelist, a column reference to any other pack kind, and a resolved name list whose length differs from $m$ (rows). With `cols_kind` $= 3$ the column names are the `barcode` column of the `cells` member.

## 1.11 Study manifest

A study manifest, published as `s1/m/<GSE>.json`, lists the sample objects of one study with their lengths, SHA-256 and member offsets. It is a JSON object (UTF-8); it is the only mutable object, and a reader must ignore keys it does not recognize. Table 9 lists the keys; “req.” marks keys a writer must write. The reference writer emits it with an indent of 1 and a final newline.

Table 9: Keys of the study manifest, of a sample entry and of a member entry.

| Key | Type | Req. | Meaning |
| --- | --- | --- | --- |
| *Manifest* | | | |
| `format` | string | yes | `"singlet-s1"` |
| `manifest_version` | integer | yes | 1; a reader must reject a value above the highest it supports |
| `gse` | string | yes | study accession |
| `rev` | string | yes | 16 hex digits, defined below |
| `samples` | array | yes | sample entries |
| `study_files` | object | yes | study-level files by name; each entry defined below |
| `created_at`, `reference_build` | string | no | creation time; reference build |
| `pipeline` | object | no | `git_sha`, `singlet_version` |
| `packs` | object | no | pack ids (32 hex) by role: `exon`, `intron`, `genes`, `whitelist`, `junctions`; each an id, a list of ids, or `null` |
| `legacy` | object | no | the legacy bundle the study was migrated from (`key`, `etag`, `bytes`, `migrated_at`, `ledger`) |
| `release_policy`, `annotations_default`, `transcode` | various | no | release-policy version, default annotation version, transcode layout |
| *Sample entry* | | | |
| `gsm` | string | yes | sample accession |
| `key` | string | yes | object key `s1/s/<GSM>/<h>.s1` |
| `bytes` | integer | yes | object length |
| `sha256` | string | yes | SHA-256 of the object, 64 hex |
| `members` | object | yes | member entries by member name, one per member-table entry |
| `n_columns`, `n_called` | integer | no | cells-table rows; called cells |
| `stats` | object | no | `median_umi`, `median_genes` over called cells |
| `provenance`, `junction_support`, `annotations` | object | no | reads used and available, strand and library-type checks; junction support; label sidecars by annotation version |
| *Member entry* | | | |
| `kind`, `flags`, `off`, `len` | integer | yes | as in the member table; `off` from the object start |
| `digest` | string | yes | member-table `digest`, 32 hex |
| `out_len`, `crc32` | integer | kinds 3–5 | as in the member table |
| `m`, `n`, `nnz`, `codec`, `chunk_cols`, `n_chunks` | integer | kind 1 | copies of the member header |
| `chunk_index` | [int, int] | kind 1 | offset from the object start and length of the chunk index |
| `names` | object | kind 1 | `meta.names` (Table 4) |
| `recipe`, `params`, `needs` | various | kind 4 | `meta` of the entry |
| `columns`, `n_rows`, `whitelist`, `called_source` | various | kind 2 | `meta` of the entry; also `called_ed` and `labels` when present |

**Consistency.** The `kind`, `off`, `len` and `digest` of every member entry must equal those of the member table, and `bytes` and `sha256` must describe the object named by `key`. `rev` is the first 16 hex digits of the SHA-256 of: `SGMREV1` and a newline; each sample key, in ascending order, followed by a newline; and for each study file in ascending order of its name, the name, one NUL, the hex SHA-256 of the file and a newline. It does not depend on timestamps.

**Study files.** Each `study_files` entry holds `size`, `crc32` and `sha256` (hex) of the file and exactly one representation: `recipe`, `params` and `needs` (derived, Section 1.1); `json` and `dumps` (the parsed JSON and the `indent`, `ensure_ascii`, `sort_keys` and `separators` that Python's `json.dumps` needs to reproduce the bytes); or `zstd_b64` (base64 of one zstd frame of the bytes). A reader that rebuilds a study file must check its size and CRC-32.

## 1.12 Versioning and compatibility

The digit `2` in the magics `SINGLET2`, `PZ2M`, `SPK2` and `CEL2` marks the container generation (generation 1 is the legacy `.singlet` bundle); a different magic is a different format. Within a generation each structure carries its own `u16` version, currently 1 everywhere: the file header, the matrix member, the pack wrapper and the cells table. JSON documents carry an integer version: `manifest_version` of the study manifest and `version` of the pack index. A reader must reject a structure whose binary version it does not know, a manifest whose `manifest_version` is above the highest it supports, and an unknown codec id, value type, names kind, pack kind, pack coder, cells `dtype` or barcode mode. Writers must write reserved bytes and unassigned flag bits as zero; readers may ignore them.

**Forward compatibility.** The member-table entry has the same layout for every kind, so a reader can parse an object that contains members of a kind it does not know. Such a reader must apply the layout rules to those entries, must otherwise skip them, must read the members it does know, and must report an error when a skipped member is requested. The same holds for derived members whose recipe it does not implement (Section 1.1), for cells columns it does not need and for JSON keys it does not recognize. New member kinds, recipes, cells columns and JSON keys can therefore be added without a new version; a change to any binary layout above requires a new version number of that structure.

## 1.13 Integrity

Three notions are kept apart. *Object identity* establishes which bytes are meant: a sample object is named by the digest16 of all its bytes and listed in the manifest with its length and SHA-256; a pack is named by the digest16 of its file and listed in the pack index with its length and SHA-256. *Byte integrity* establishes that bytes read are the bytes written: CRC-32 of the matrix member header and of regenerated bytes, the structural checks, and the end-state checks of codec 1. *Logical integrity* establishes that the decoded content is the content the writer encoded: the canonical matrix digest (Section 1.8) and the cells-table digest (Section 1.9), which cover values, names and key/values. The `digest` fields of the member table, the manifest and the matrix header *name* logical content; comparing them identifies the matrix being read and checks none of its bytes. Version 1 has no per-chunk checksum and no checksum of the file header, the member table, the side sections or the cells table; its zstd frames carry no content checksum. Table 10 lists each mechanism.

**What the end-state check detects.** An error in an initial state, or in a word bit consumed by a symbol decode, makes the decode diverge and is detected unless all $L$ final states happen to equal $2^{16}$ with the word count matching (the probability of a miss is not quantified). The check misses: (i) an error in a word bit consumed by a raw field, which is shifted out of the state unchanged: a residual extra bit (counts of 9 and above) changes only the value; a gap extra bit changes the stored id and every later id of that lane in that column, and escapes whenever the position contexts of the following symbols are unchanged; (ii) errors in the *pp0* values (not entropy coded; they shift the ids of a lane's first column); (iii) errors in the row keys, which always give a valid permutation; (iv) errors in names and key/values; (v) any error in a chunk with $N = 0$. Codec-2 chunks have no end state (Section 1.7).

**Full and partial reads.** A reader that holds the whole object can verify all three notions. A range (partial) reader that fetches a matrix member's prefix and some chunk runs can verify the header CRC, the structure of the chunk index, tables and row keys, the structural and end-state checks of every chunk it decodes, and that the header digest equals the manifest's (identity). It cannot verify the object digest16 or SHA-256, the canonical matrix digest or the cells-table digest, which need bytes it does not fetch, and it cannot detect errors (i)–(v) in the bytes it read, errors in the file header or member table (the reference client takes offsets from the manifest and does not read the table), errors in a cells-table column that still decodes to `n_rows` values, or wrong ids or values in a codec-2 chunk whose streams stay well formed. The reference client also checks the status and `Content-Range` of every ranged response against the manifest's object length.

Table 10: Integrity mechanisms, what they cover, the reader requirement and where the reference implementation applies them.

| Mechanism | Covers | Requirement; reference use |
| --- | --- | --- |
| *Object identity* | | |
| Object digest16 (key) and SHA-256 and length (manifest) | every byte of the object, including file header and member table | should on a whole-object download; download (on by default), offline verifier |
| Pack digest16 (id) and SHA-256 and length (index) | every byte of a pack | digest16 must on every pack read, SHA-256 must after a download; always |
| Member digest in manifest, member table and matrix header | names the logical matrix; no bytes | may; the client compares header and manifest on every ranged matrix read |
| *Byte integrity* | | |
| CRC-32 of the matrix member header | header bytes 0–251 | must; every open |
| Structural checks | section bounds, chunk index, table rules, LEB, STREAM and J-stream lengths, codec-2 sums | must; every open and decode |
| Count-stream end state | column counts of a codec-1 chunk | must; every decoded chunk and every count-only read |
| Lane-stream end state ($X_l = 2^{16}$, exact word count) | entropy-coded part of a codec-1 chunk | must; every decoded chunk with $N > 0$ |
| Row id below $m$ | decoded ids | must before indexing; codec 2 always, codec 1 in canonical mode |
| CRC-32 and length | regenerated bytes of kinds 3 and 5 | must when the bytes are regenerated; always |
| CRC-32 and length, or digest | regenerated bytes or matrix of kind 4 | may; offline verifier |
| *Logical integrity* | | |
| Canonical matrix digest | the whole logical matrix, names and key/values | may; on request: `verify=True` or `SINGLET_S1_VERIFY=1` in the client (when rows are a pack and columns cells or a pack), `verify_matrix_digest`, the writer's self-check, the offline verifier |
| Cells-table digest | every column of the cells table | may; offline verifier |

## 1.14 Decoder implementations

The scalar loop of Section 1.6 defines codec-1 decoding. A decoder may use any instruction set or degree of parallelism (scalar code, AVX2, or other vector instructions); every decoder must produce the same stored ids, values and column counts as that loop for every valid stream, and the same accept or reject decision for every input. All codec-1 arithmetic is on 32-bit unsigned integers; $\lambda(\cdot)$ in pos and $\kappa_{\mathrm{raw}}$ may be computed by any exact method, for example from the exponent of an integer-to-binary32 conversion, which is exact below $2^{24}$ (valid streams stay below $2^{21} + 2$). All decoders support $L \in \{16, 32, 64\}$.

The reference library contains the scalar loop and an AVX2 kernel; the AVX2 kernel needs AVX2, BMI2 and POPCNT and the YMM state enabled by the operating system ($\mathrm{XCR0} \wedge \texttt{0x6} = \texttt{0x6}$), and uses gathers, `vpermd` refills through a lookup table and `vcvtdq2ps` for $\lambda$. Kernels are compiled with per-function target attributes, so no architecture flag is needed, and the fastest kernel the CPU supports is chosen at run time. `PZ2_ISA=scalar` or a per-call option selects the scalar loop; on non-x86 targets or with `PZ2_SCALAR_ONLY` only the scalar loop exists. SHA-256 for the canonical digest has a separate path for the x86 SHA extensions, chosen at run time and disabled by `PZ2_ISA=scalar`.


\end{document}